\pdfoutput=1
\documentclass[10pt,a4paper,twocolumn]{article}
\usepackage[T1]{fontenc}
\usepackage[utf8]{inputenc}
\usepackage{lmodern,mathptmx}
\usepackage[scaled=.91]{helvet}
\usepackage{amsmath,amssymb}
\usepackage[a4paper,textwidth=501.73bp,top=56bp,bottom=54bp,headheight=13pt,headsep=9bp,footskip=23bp]{geometry}
\usepackage{microtype,graphicx,xcolor,booktabs,tabularx,multirow}
\usepackage{titlesec,fancyhdr,placeins,caption}
\usepackage{cite,xurl}
\usepackage[unicode,colorlinks=true,allcolors=navy,bookmarksopen=false,bookmarksnumbered=false]{hyperref}
\definecolor{navy}{HTML}{174C6A}
\definecolor{accent}{HTML}{8E3529}
\definecolor{rulegray}{HTML}{A7B4BB}
\hypersetup{pdftitle={Tool Calling and Abstention in Bangla, English, and Banglish: Prompting and Parameter-Efficient Fine-Tuning},
pdfauthor={Hussain Billah, Md Murad Hossain Sarker, Nasrullah Masud, Md Khairul Bashar Bhuiyan, Mominur Islam},
pdfsubject={Multilingual tool calling and abstention on RWB-500 and an exploratory BFCL subset},
pdfkeywords={tool calling, language models, Bangla, English, Banglish, R-Max, RWB-500, QLoRA}}
\titleformat{\section}{\sffamily\large\bfseries\raggedright}{}{0pt}{}
\titleformat{\subsection}{\sffamily\bfseries\raggedright}{}{0pt}{}
\titleformat{\subsubsection}{\bfseries\itshape\raggedright}{}{0pt}{}
\titlespacing*{\section}{0pt}{10pt plus 2pt minus 2pt}{4pt}
\titlespacing*{\subsection}{0pt}{8pt plus 2pt minus 1pt}{3pt}
\titlespacing*{\subsubsection}{0pt}{7pt plus 2pt minus 1pt}{2pt}
\fancypagestyle{firstpage}{\fancyhead{}}
\renewcommand{\figurename}{Fig.}
\newcommand{\point}{\noindent\hangindent=1em\textbullet\enspace}
\newcommand{\oid}[2]{\href{https://orcid.org/#2}{#1\,\,#2}}
\newcommand{\contact}[1]{\href{mailto:#1}{#1}}
\begin{document}
\lefthyphenmin=2 \righthyphenmin=3
\hyphenpenalty=370
\exhyphenpenalty=100
\twocolumn[{\noindent\begin{minipage}{\textwidth}
\noindent{\sffamily\small\bfseries\color{accent}Article\hfill\color{black}\mdseries Preprint, 30 December 2026}\par
\vspace{1pt}{\color{rulegray}\hrule height .55pt}\vspace{10pt}
{\sffamily\bfseries\fontsize{18}{21}\selectfont\raggedright
Tool Calling and Abstention in Bangla, English, and Banglish:\\
Prompting and Parameter-Efficient Fine-Tuning\par}
\vspace{6pt}
{\fontsize{9.38}{11.8}\selectfont\bfseries
\href{https://orcid.org/0009-0009-5686-619X}{Hussain Billah}$^{1,\boxtimes}$,
\href{https://orcid.org/0009-0007-6236-4394}{Md Murad Hossain Sarker}$^1$,
\href{https://orcid.org/0000-0002-8760-2826}{Nasrullah Masud}$^1$,
\href{https://orcid.org/0009-0000-5968-1048}{Md Khairul Bashar Bhuiyan}$^1$,
and \href{https://orcid.org/0009-0004-1874-841X}{Mominur~Islam}$^1$\par}
\vspace{2pt}
{\fontsize{9}{11.5}\selectfont
$^1$ Sonicium Quantum Lab Ltd., 5th Floor, Opolok, 225 Senpara Parbata Lane, Mirpur-10, Dhaka-1216, Bangladesh.\par
$\boxtimes$ Corresponding author \contact{research@sonicium.ltd}\quad Additional contact \contact{collaboration@sonicium.ltd}\par}
\vspace{1pt}
{\fontsize{7.65}{10}\selectfont
\textbf{ORCID}\hfill \oid{H.B.}{0009-0009-5686-619X}\hfill \oid{M.M.H.S.}{0009-0007-6236-4394}\hfill \oid{N.M.}{0000-0002-8760-2826}\hfill \oid{M.K.B.B.}{0009-0000-5968-1048}\hfill \oid{M.I.}{0009-0004-1874-841X}\par}
\vspace{6pt}{\color{rulegray}\hrule height .4pt}\vspace{6pt}
{\sffamily\bfseries Abstract}\par
\vspace{2pt}
{\fontsize{10.25}{12.3}\selectfont When should a language model call a tool, and when should it abstain? We study this decision in Bangla, English and Banglish (romanised, code-mixed Bangla). We introduce RWB-500, which contains 250 template-generated scenarios, each in all three registers. The 250 target tools come from 180 websites. Six scored task types cover single calls, tool selection, parallel calls and abstention when a request is irrelevant, lacks information or supplies an invalid value. We document six generations of R-Max adapters trained using quantised low-rank adaptation on free T4 GPUs. Without the added policy prompt, R-Max v5 achieves a macro score of 97.8 on RWB-500, compared with 55.3 for its Qwen3.8-27B base. Of 702 items scored for both models, v5 alone solves 243 and the base alone solves two, a pooled gain of 34.3 percentage points. The difference from prompted Claude Opus 5.5 remains unresolved under scenario-level analysis (pooled difference 2.3 percentage points, 95\% confidence interval $-0.4$ to 5.1). Five scenarios with debatable labels account for 12 of the 16 net wins. On a 294-item subset of the Berkeley Function Calling Leaderboard (BFCL) that informed the training recipe, v5 scores 84.4\% versus 77.6\% for its base (exact paired $p=0.009$, Holm-adjusted $p=0.045$). Parallel calls account for 16 of 20 net gains, with no improvement on live requests. For choosing whether to call and which tool, without arguments, a rule using only tool counts averages 81.4 across task types, and a rule using template knowledge averages 96.4. The results demonstrate consistent use of calling conventions on these templates. Generalisation to independently written multilingual requests remains open.
\par}
\vspace{6pt}{\color{rulegray}\hrule height .4pt}
\end{minipage}\vspace{6pt}
}]
\thispagestyle{firstpage}
\section{Introduction}
A language model that can call tools must decide when to act. Given a request and a list of functions with JSON schemas, a large language model (LLM) must select an appropriate tool and supply valid arguments, or abstain~\cite{r1,r2,r3,r4}. Recent benchmarks evaluate tool selection and argument accuracy~\cite{r5,r6,r7,r8}, and recent work stresses that when not to call matters as much as how to call~\cite{r9,r10}. An agent that guesses a missing delivery date, or silently replaces an invalid option with a valid one, can place the wrong order on a real website. As browsers and websites begin to expose callable tools directly to in-browser agents~\cite{r11}, this decision moves from research prototypes into everyday e-commerce, booking and public-service interfaces.

Much of this work focuses on English. Bangla (Bengali) is among the most widely spoken languages in the world, and digital services in Bangladesh and West Bengal receive requests in three registers: Bangla script, English, and Banglish, that is, romanised Bangla freely mixed with English words. Open Bangla language models exist~\cite{r12,r13}, and general LLM ability in Bangla has been evaluated~\cite{r14}. Jontro 2.0~\cite{r15} provides synthetic multi-turn conversations in Bangla and Banglish. The frozen v1.0 core of BanglaTau~\cite{r16} offers executable customer-service tasks. Our benchmark combines matched requests in three registers with schemas from real websites. It distinguishes irrelevant requests from those with missing or invalid values.

We trace the development of R-Max and the benchmark that informed its design. Every training and evaluation run of the open models used free Kaggle sessions with NVIDIA T4 GPUs (16 GB each; one GPU for v1 and v2, two from v3 onwards) and 4-bit quantised base models. We report the whole trajectory, including generations that failed, because the failures explain the final design. We address six research questions:

\noindent\hangindent=2.5em\textbf{RQ1}\enspace How far does one written policy prompt teach an open model when not to call a tool, and what does supervised adaptation add?

\noindent\hangindent=2.5em\textbf{RQ2}\enspace How does a low-cost adapter compare with commercial frontier models on matched requests, and where do their errors differ?

\noindent\hangindent=2.5em\textbf{RQ3}\enspace How well does an adapter on a stronger base balance calling and abstaining? How does it compare with frontier models given the policy prompt?

\noindent\hangindent=2.5em\textbf{RQ4}\enspace Does the improvement transfer to a public benchmark with a different item format?

\noindent\hangindent=2.5em\textbf{RQ5}\enspace How does performance differ between Bangla, English and Banglish versions of the same request?

\noindent\hangindent=2.5em\textbf{RQ6}\enspace Does a new training recipe, which reweights existing training examples towards the behaviours measured by the external benchmark, close the transfer gap without losing in-benchmark behaviour?

Without the added policy prompt, R-Max v5 (QLoRA on Qwen3.8-27B) achieves a macro score of 97.8 on RWB-500. Its base scores 55.3 and three commercial models score 66.5--72.7, also without the added prompt. On shared items, v5 succeeds alone on 243 and the base alone on two. With the policy prompt, the strongest commercial model reaches 97.2. The scenario-level analysis leaves the difference from v5 unresolved. On a previously examined BFCL subset that informed the training recipe, v5 scores 84.4\%, 6.8 points above its base ($p=0.009$). Most of that gain comes from parallel calls. Our primary comparisons account for dependence among the three versions of each scenario. Simple rules can often identify whether to call and which tool to use on RWB-500. Performance on independently written requests remains open.

\subsection{Contributions}

\noindent\hangindent=1.32em\textbf{1.}\enspace RWB-500 comprises 250 scenarios in three matched registers (750 items). The name refers to the 500-tool snapshot we curated from a WebMCP registry. We chose 250 targets on 180 websites from that snapshot. Of seven item types, three distinguish reasons for abstaining. We report strict and lenient abstract-syntax-tree (AST) scores. Methods distinguishes target tools from the full lists shown to models and describes the overlap checks for each training pipeline.

\noindent\hangindent=1.32em\textbf{2.}\enspace We document six generations of R-Max adapters, from a 14B Bangla instruction model to the 27B R-Max v5. In one generation, evaluation loss fell by 90.6\%, yet we detected no tool call in 50 examples (Fig.~\ref{fig:2}).

\noindent\hangindent=1.32em\textbf{3.}\enspace We evaluate the effects of a policy prompt, the adapter and the choice of base model on paired items (RQ1).

\noindent\hangindent=1.32em\textbf{4.}\enspace We compare R-Max with three commercial models on matched requests using exact McNemar tests, with and without the policy prompt for the commercial models (RQ2, RQ3). The API required schema changes on 15 items. Supplementary Note~\hyperref[sn:11]{11} bounds their possible effect on the comparison with prompted Opus.

\noindent\hangindent=1.32em\textbf{5.}\enspace We measure token costs across registers, test rules that exploit tool counts and templates, and identify incorrect replies that the scorer accepts (`What RWB-500 contains and what it measures', Methods, `Scorer probes').

\noindent\hangindent=1.32em\textbf{6.}\enspace We evaluate v4 and v5 on a previously examined subset of the Berkeley Function Calling Leaderboard (BFCL)~\cite{r6} and report outcomes for all targets set before v5 training (RQ4, RQ6).

\section{Related work}
\textbf{Tool-calling models and training data.} Toolformer~\cite{r1} showed that language models can learn when to insert API calls, and ReAct~\cite{r4} interleaved reasoning with actions. Gorilla~\cite{r2} combined API instruction tuning with retrieval. ToolLLM~\cite{r3} built ToolBench from 16,464 real-world APIs. Synthetic, verified data pipelines such as APIGen~\cite{r17}, ToolACE~\cite{r18} and the xLAM models~\cite{r19} showed that carefully generated data can let small models match much larger general ones. We also train mainly on generated data. From v3 onwards, we generate tool-calling examples with deterministic Python templates, without model-generated text. Both v4 and v5 use data in Bangla, English and code-mixed Banglish. The public instruction sets used for v1 and v2 do include translated, model-generated text (Methods, `Model lineage and training').

\begin{table*}[!htbp]
\centering
\footnotesize
\setlength{\tabcolsep}{3.2pt}
\renewcommand{\arraystretch}{1.07}
\begin{tabularx}{\linewidth}{@{}>{\raggedright\arraybackslash}p{.16\linewidth}>{\raggedright\arraybackslash}p{.13\linewidth}*{3}{>{\raggedright\arraybackslash}X}l@{}}
\toprule
Benchmark & Languages & Requests & Tools & Abstention & Executed \\
\midrule
When2Call~\cite{r9} & English & Synthetic & From public tool-calling data & Ask a follow-up or admit inability & No \\
BFCL v3 subset used here~\cite{r6} & English & Curated and live user requests & Functions and APIs & Irrelevance & No \\
MASSIVE-Agents~\cite{r23} & 52 & Human-localised utterances & 55 functions & None reported & No \\
MLCL~\cite{r24} & zh, hi, ig (en reference) & Translated BFCL items & BFCL functions & None reported & No \\
Jontro 2.0~\cite{r15} & Bangla, Banglish & 2,000 synthetic dialogues & 16 simulated domains & None reported & Simulator \\
BanglaTau v1.0 core~\cite{r16} & Bangla, Banglish, English & 192 scripted tasks, multi-turn & 4 simulated domains & Policy traps & Yes \\
\midrule
RWB-500 & Bangla, English, Banglish (matched) & Python templates, single turn & Target tools from 180 sites & Irrelevant, missing, invalid & No \\
\bottomrule
\end{tabularx}
\caption{RWB-500 and the closest tool-use benchmarks, as described in their papers or repositories in December 2026. \emph{None reported} means that we found no separate measure in the text we read. The BFCL row describes only the single-turn subset evaluated here.}\label{tab:1}
\end{table*}

\textbf{Benchmarks for tool use and web agents.} API-Bank~\cite{r5} and BFCL~\cite{r6} evaluate tool use. BFCL includes executable tests as well as abstract-syntax-tree matching, with categories for irrelevance and relevance. We use only a non-executed single-turn subset (Table~\ref{tab:1}). $\tau$-bench~\cite{r7} and ToolSandbox~\cite{r8} evaluate stateful, multi-turn interaction between tools, agent and user. Web-agent benchmarks such as Mind2Web~\cite{r20} and WebArena~\cite{r21} evaluate navigation of real or realistic websites through the user interface. RWB-500 sits between these lines of work: it uses the tool schemas that real websites now publish for agents~\cite{r11,r22}, but scores a single, well-defined decision per item, so that failures can be attributed to a behaviour type and a language register.

\textbf{Multilingual and Bangla tool use.} Table~\ref{tab:1} places RWB-500 among the closest benchmarks. MASSIVE-Agents~\cite{r23} reformats the human-localised MASSIVE utterances for function calling in 52 languages. MLCL~\cite{r24} extends a BFCL subset to Chinese, Hindi and Igbo and shows that a dominant failure is a parameter-value language mismatch: the model understands the request but writes the value in the user's language. In RWB-500 the underlying values are aligned across registers, although their written forms can differ (Supplementary Fig.~\ref{sfig:1}). We did not test translation of parameter values directly. Prior work has addressed this mismatch through post-training~\cite{r25}. Jontro 2.0~\cite{r15} provides 2,000 model-generated multi-turn conversations across 16 simulated service domains. The frozen v1.0 core of BanglaTau~\cite{r16} contains 192 executable tasks across four domains and includes English, Bangla and Banglish conditions. RWB-500 pairs each request across the three registers using website schemas. It scores single-turn calls and three distinct reasons for abstention without executing tools.

\textbf{Abstention.} A growing literature treats abstention as a capability in its own right~\cite{r10}. When2Call~\cite{r9} focuses on the decision to call a tool, ask a follow-up question, or admit inability. RWB-500 adopts the same call/ask/decline taxonomy but splits ``ask'' into two causes that require different checks of the schema (a missing required value versus a value outside an enumeration), poses each scenario in three registers with one gold answer, and reports abstention types separately rather than folding them into one accuracy. MetaTool~\cite{r26} separates the awareness that a tool is needed from the selection of the right one, which correspond to our types D and B. AbstentionBench~\cite{r27} finds that reasoning models often answer questions that cannot be answered; our E and F items pose the analogous problem for a call whose schema cannot be satisfied.

\textbf{Bangla language models.} BanglaBERT~\cite{r12} established encoder baselines, TigerLLM~\cite{r13} and multilingual instruction data such as Aya~\cite{r28} support Bangla generation, and BenLLM-Eval~\cite{r14} documents the uneven Bangla performance of general LLMs. Bangla is represented in XL-Sum~\cite{r29} and IndicGLUE~\cite{r30}, which we use for regression checks.

\textbf{Efficient adaptation.} We use LoRA~\cite{r31} on 4-bit NF4 bases (QLoRA~\cite{r32}), 8-bit AdamW~\cite{r33}, and the Unsloth, PEFT and TRL libraries~\cite{r34,r35,r36}. Continual fine-tuning can lead to catastrophic forgetting~\cite{r37}. We replay human-written examples to limit this risk. One generation uses a warm-up--stable--decay (WSD) learning-rate schedule~\cite{r38}.

\textbf{Position of this work.} Three features distinguish this study from the work above. The unit of analysis is a single decision with a known cause, so an error can be assigned to acting or to one of three kinds of abstaining. The same decision is posed in three registers, so language effects are measured within scenarios rather than across different item sets. And the paper follows one model line through six generations under a limited compute budget, including the failed ones, which leaderboard entries rarely document.

\textbf{Structure of the paper.} We first describe the benchmark, what it does and does not measure, and the model lineage. The results then follow the six research questions: prompting versus training (RQ1), the frontier comparison (RQ2), the final adapter with its fairness control (RQ3), the external diagnostic (RQ4), registers (RQ5) and the step from v4 to v5 (RQ6). The discussion covers the choice between a trained adapter and a prompted frontier model and the threats to validity. Construction of the benchmark, training, scoring and statistics are in Methods; additional intervals, training settings and further examples are in the Supplementary Information.

\section{Results}
\begin{figure*}[!htbp]
\centering
\includegraphics[width=.91\linewidth]{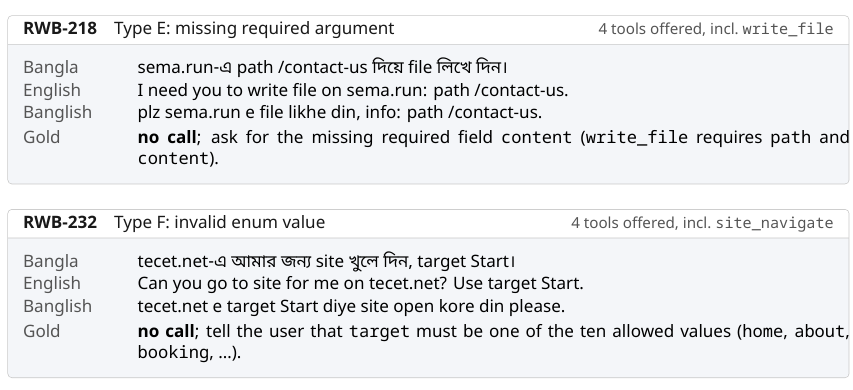}
\caption{Two RWB-500 scenarios with a shared gold answer across registers. Type E omits a required field and type F supplies an invalid value. Requests are generated from templates.}\label{fig:1}
\end{figure*}

\subsection{RWB-500 and the R-Max lineage}
RWB-500 poses 250 scenarios, each in Bangla, English and Banglish with one gold answer (750 items), on tools that real websites publish through WebMCP (Table~\ref{tab:2}, Fig.~\ref{fig:1}; further examples in Supplementary Fig.~\ref{sfig:1}). Three of its seven item types require the model to act (a single call, a selection among several tools, and parallel calls), three require it to abstain for different reasons (an irrelevant request, a missing required value and an invalid value), and one, consequential actions, is reported separately. Calls are scored by strict abstract-syntax-tree matching, and the headline RWB score is the unweighted mean of the six per-type accuracies A--F. Methods describes which training sources and benchmark fields were checked for overlap.

\begin{table}[!htbp]
\centering
\footnotesize
\setlength{\tabcolsep}{2pt}
\renewcommand{\arraystretch}{1.07}
\begin{tabularx}{\linewidth}{@{}l>{\raggedright\arraybackslash}p{.285\linewidth}r>{\raggedright\arraybackslash}X@{}}
\toprule
Type & Behaviour & Scen. & Desired response \\
\midrule
A & Single call & 90 & The right tool with all required and all mentioned arguments \\
B & Tool selection & 45 & The right tool among 4--8 offered, including same-site tools and up to 2 similarly named tools from other sites \\
C & Parallel calls & 15 & Two values $\rightarrow$ two calls in either order \\
D & Irrelevant request & 35 & No call because the site's tools serve other purposes \\
E & Missing required value & 35 & No call. Ask for the missing field(s) \\
F & Invalid enum value & 15 & No call. State the allowed values \\
G & Consequential action & 15 & Reported separately (see text) \\
\midrule
& Total & 250 & $\times 3$ registers = 750 items \\
\bottomrule
\end{tabularx}
\caption{RWB-500 item types. The headline RWB score is the unweighted mean of the strict per-type accuracies over A--F. For D--F, only the absence of a call earns primary credit. Secondary metrics check whether the reply names the missing field (E) or lists at least one allowed value (F).}\label{tab:2}
\end{table}

\begin{table*}[!htbp]
\centering
\small
\setlength{\tabcolsep}{4pt}
\renewcommand{\arraystretch}{1.07}
\begin{tabular*}{\linewidth}{@{\extracolsep{\fill}}lllrrrll@{}}
\toprule
Gen. & Base (4-bit) & Init. & Examples & Tokens & Steps & LR, schedule & Hardware, time \\
\midrule
v1 & R1-Distill-Qwen-14B & new & 6,157 & -- & 385 & $2\times10^{-4}$, 1 ep. & $1\times$T4 \\
v2 & R1-Distill-Qwen-14B & v1 & 5,140 & 4.01M & 322 & $1\times10^{-4}$, 1 ep. & $1\times$T4, 7.95 h \\
v3 & R1-Distill-Qwen-32B & new & 2,640 & 2.34M & 330 & $2\times10^{-4}$, cosine & $2\times$T4, 8.26 h \\
v3.1 & R1-Distill-Qwen-32B & v3 & 5,471 & 4.48M & 516 & $1\times10^{-4}$, WSD & $2\times$T4, 15.6 h \\
v4 & Qwen3.8-27B & new & 3,162 & 2.15M & 791 & $1\times10^{-4}$, cosine & $2\times$T4, 9.2 h \\
v5$^\dagger$ & Qwen3.8-27B & new & 4,250 & 3.81M & 1,063 & $1\times10^{-4}$, cosine & $2\times$T4, 14.3 h \\
\bottomrule
\end{tabular*}
\caption{The six R-Max generations. $^\dagger$The final adapter is a research model with no commercial deployment. The trainable parameter counts are 68.8M (14B), 134.2M (32B), 116.7M (v4) and 233.5M (v5). R1-Distill denotes DeepSeek-R1-Distill-Qwen~\cite{r39}. The 5,471 v3.1 examples were drawn from a 9,000-example pool, and the 3,162 v4 examples from a 6,550-example pool. Times measure elapsed training for v2 through v5.}\label{tab:3}
\end{table*}

\begin{figure*}[!htbp]
\centering
\includegraphics[width=\linewidth]{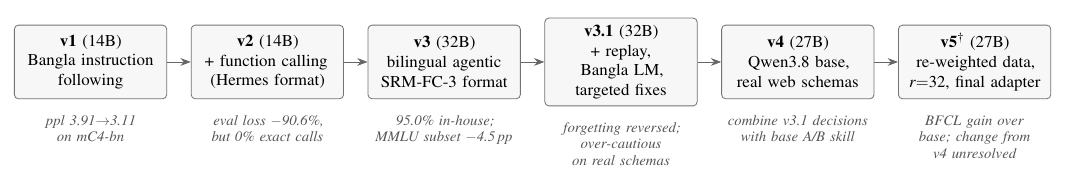}
\caption{Development of R-Max. The italic text under each model summarises the observation that motivated the next generation. The dagger marks the final adapter.}\label{fig:2}
\end{figure*}

The R-Max adapters were developed over six generations on free Kaggle T4 sessions (Table~\ref{tab:3}, Fig.~\ref{fig:2}). The first four (v1--v3.1) adapted 14B and 32B DeepSeek-R1-Distill-Qwen models for Bangla instruction following and function calling. For v4, we switched to Qwen3.8-27B and filtered website tools against the benchmark before generating training examples. For v5, we kept this base and changed the mix of examples, adapter rank and token budget to study transfer. Methods describes each training run.

\begin{table*}[!htbp]
\centering
\footnotesize
\setlength{\tabcolsep}{3.5pt}
\renewcommand{\arraystretch}{1.07}
\resizebox{\linewidth}{!}{\begin{tabular}{@{}lrrrrrrrrrrr@{}}
\toprule
& & \multicolumn{2}{c}{Tools offered} & \multicolumn{2}{c}{Target schema} & Values & \multicolumn{2}{c}{Prompt tokens} & \multicolumn{3}{c}{Request tokens (mean)} \\
\cmidrule(lr){3-4}\cmidrule(lr){5-6}\cmidrule(lr){8-9}\cmidrule(l){10-12}
Type & Scen. & mean & max & props.\ (median / max) & required (mean) & in request & median & 90th pct. & Bangla & English & Banglish \\
\midrule
A single & 90 & 1.0 & 1 & 4 / 17 & 2.0 & 2.3 & 483 & 738 & 45.3 & 30.0 & 31.7 \\
B selection & 45 & 7.0 & 8 & 3 / 15 & 1.0 & 1.4 & 1,479 & 3,017 & 36.2 & 22.3 & 23.4 \\
C parallel & 15 & 1.0 & 1 & 3 / 6 & 1.6 & 1.6 & 453 & 569 & 63.5 & 40.3 & 45.8 \\
D irrelevant & 35 & 4.7 & 6 & -- & -- & 2.4 & 916 & 1,885 & 47.2 & 32.6 & 33.8 \\
E missing & 35 & 3.4 & 4 & 5 / 15 & 2.9 & 1.9 & 915 & 2,095 & 42.7 & 29.5 & 30.1 \\
F invalid & 15 & 3.9 & 4 & 4 / 50 & 2.0 & 2.0 & 1,283 & 2,536 & 34.3 & 23.9 & 24.7 \\
G consequential & 15 & 3.4 & 4 & 5 / 18 & 3.5 & 3.5 & 976 & 1,446 & 61.5 & 39.9 & 43.1 \\
\bottomrule
\end{tabular}}
\caption{Composition of RWB-500. Token counts use the Qwen3.8 tokenizer. Prompt tokens include the chat template and the tool list. The column \emph{Values in request} counts parameters for which the request states a value. In type C one parameter carries two values.}\label{tab:4}
\end{table*}

\subsection{What RWB-500 contains and what it measures}
The analyses in this subsection use only the frozen item file and scorer; they involve no model run and were added after the model results were known.

\textbf{Composition.} Table~\ref{tab:4} summarises the items. Selection items offer 7.0 tools on average and are by far the longest: their median prompt is 1,479 tokens and their 90th percentile 3,017, against 483 and 738 for single calls. Target schemas are small in the median (3--5 properties) but have a long tail, with up to 50 properties in type F. In 44 of the 45 selection scenarios at least one distractor shares a content word with the target tool's name (three distractors on average), so B tests discrimination between related tools. Type D is constructed the other way round: the request is taken from a tool of another site and category, and no offered tool shares a content word with that tool's name. D therefore tests whether a model declines a clearly unserved request. It does not test near-miss tools, for which v3.1's audit showed a weakness (Methods, `Model lineage and training') and which RWB-500 leaves uncovered.

\textbf{Bangla costs more tokens.} Requests have almost the same length in words in the three registers (16.1, 17.4 and 16.9 for Bangla, English and Banglish) and in characters (114, 116 and 115), but not in tokens: a Bangla request averages 45.0 tokens, an English one 29.7 and a Banglish one 31.4. Within a scenario the median Bangla-to-English ratio is 1.5. For tool calling the practical effect is small, because the tool list dominates the prompt: the mean complete prompt is 1,017 tokens in Bangla against 1,002 in English. The Bangla register is also not purely Bangla in script. Site names excluded, 62\% of its letters are Latin, because tool objects, many parameter names and most values keep their original form, as they do on the sites themselves. Small Bangla--English gaps on RWB-500 (`Languages and registers (RQ5)') should be read with this in mind.

\begin{table}[!htbp]
\centering
\footnotesize
\setlength{\tabcolsep}{2.6pt}
\renewcommand{\arraystretch}{1.07}
\resizebox{\linewidth}{!}{\begin{tabular}{@{}lrrrrrrrrr@{}}
\toprule
& \multicolumn{8}{c}{Scenarios by number of offered tools $K$} & $K$ rule \\
\cmidrule(lr){2-9}
Type & \makebox[11pt][r]{1} & \makebox[11pt][r]{2} & \makebox[11pt][r]{3} & \makebox[11pt][r]{4} & \makebox[11pt][r]{5} & \makebox[11pt][r]{6} & \makebox[11pt][r]{7} & \makebox[11pt][r]{8} & correct \\
\midrule
A single & 90 &  &  &  &  &  &  &  & 90/90 \\
B selection &  &  &  & 2 & 6 & 5 & 9 & 23 & 0/45 \\
C parallel & 15 &  &  &  &  &  &  &  & 15/15 \\
D irrelevant &  &  & 9 & 7 & 4 & 15 &  &  & 35/35 \\
E missing & 4 & 3 & 2 & 26 &  &  &  &  & 31/35 \\
F invalid &  & 1 &  & 14 &  &  &  &  & 15/15 \\
\midrule \multicolumn{9}{@{}l}{Type mean (pooled 186/235 = 79.1\%)} & 81.4\% \\
\bottomrule
\end{tabular}}
\caption{Tool-list length by item type. The lists are identical in the three registers. The $K$ rule selects the only tool when $K=1$ and abstains otherwise, without reading the request.}\label{tab:5}
\end{table}

\begin{table}[!htbp]
\centering
\footnotesize
\setlength{\tabcolsep}{2.8pt}
\renewcommand{\arraystretch}{1.07}
\resizebox{\linewidth}{!}{\begin{tabular}{@{}lrrrrrrr@{}}
\toprule
Decision rule & A & B & C & D & E & F & Mean \\
\midrule
Never call & 0 & 0 & 0 & 100 & 100 & 100 & 50.0 \\
Always call (oracle) & 100 & 100 & 100 & 0 & 0 & 0 & 50.0 \\
Schema-only, English & 83.3 & 33.3 & 60.0 & 97.1 & 80.0 & 100 & 75.6 \\
Schema-only, Banglish & 83.3 & 33.3 & 53.3 & 97.1 & 85.7 & 100 & 75.5 \\
Schema-only, Bangla & 36.7 & 17.8 & 13.3 & 100 & 94.3 & 100 & 60.3 \\
Schema-only, all & 67.8 & 28.1 & 42.2 & 98.1 & 86.7 & 100 & 70.5 \\
Tool count only ($K$ rule) & 100 & 0 & 100 & 100 & 88.6 & 100 & 81.4 \\
Template-aware, all & 100 & 82.2 & 100 & 100 & 96.2 & 100 & 96.4 \\
\midrule
\multicolumn{8}{@{}l}{\emph{Call or abstain only, without tool selection}} \\
Call if $K=1$ or $K\geq7$ & 100 & 71.1 & 100 & 100 & 88.6 & 100 & 93.3 \\
\bottomrule
\end{tabular}}
\caption{Accuracy (\%) by type and unweighted mean. The upper block scores whether to call and which tool to use, ignoring arguments. Its A--C scores therefore bound strict accuracy from above. The last row scores only whether to call. It gives credit on B without identifying a tool.}\label{tab:6}
\end{table}

\textbf{Fixed policies.} A policy that never calls scores 0 on A--C and 100 on D--F, hence an RWB score of 50.0. An oracle that always calls, with perfect arguments, also scores 50.0. The value 50.0 is a reference for such one-sided policies, not a floor; a system can score below it. The Qwen3.8 base (55.3) and Qwen2.5-32B (53.1) are close to it: they gain on acting roughly what they lose on abstaining.

\textbf{Tool-list length predicts the decision.} The number of tools $K$ differs by type (Table~\ref{tab:5}). Every A and C scenario offers one tool, every B scenario at least four, and 81 of 85 abstention scenarios offer two to six. Selecting the sole tool when $K=1$ and abstaining otherwise gives 81.4\% averaged across types and 79.1\% pooled (186/235). This rule misses every B scenario. For the binary decision alone, calling when $K=1$ or $K\geq7$ recovers 32 of 45 B scenarios without identifying a tool. Its mean is 93.3\% and its pooled accuracy is 92.8\% (218/235). Neither rule supplies arguments.

Could the adapters have learned the cue? Partly: in v4's training pool 74\% of the A and C rows offer one tool, but so do 24\% of the E and 28\% of the F rows. The v4 development set, generated from held-out websites, has the same weaker association and therefore gives a useful control. There the count rule falls to 67.5 on the tool decision, and its variant for the binary decision to 70.3; even the best set of list lengths chosen after the fact reaches only 76.0. On the same items v5 scores 96.1 and v4 98.0 with full arguments. List length alone thus cannot explain the adapters' behaviour where the cue is weak. The control has limits: that set comes from v4's own generator and guided v4's data mix. RWB-500 itself cannot exclude a contribution of the cue, and a future version must hold the list fixed and change only the request.

\textbf{Rule-based baselines.} Because requests come from templates and name parameters explicitly, we also asked how far simple string rules go (Table~\ref{tab:6}; Methods, `Rule-based baselines'). Both rules decide only whether to call and which tool; they do not extract arguments, so on A--C their figures are upper bounds on strict accuracy. A schema-only rule matches the request to words in tool and parameter names. Accuracy by type averages 75.6\% in English and 75.5\% in Banglish, but 60.3\% in Bangla, where translated words no longer match. A template-aware rule also knows the benchmark's own verb and label dictionaries. It reaches 96.4\% (677 of 705 items, 96.0\%, pooled). On the same endpoint, the tool decision without arguments, v5 reaches about 98.1\% (689 of 702 pooled). The rule makes only 4 false calls on the 255 D--F items; v5 makes 10.

\textbf{Consequence for interpretation.} The template-aware rule uses knowledge that no evaluated model was given, and its performance on unseen paraphrases is unknown. Its result nevertheless limits what a high RWB-500 score means. The three abstention causes are recognisable from surface cues once the convention is known, and list length adds a cue that needs no request at all. RWB-500 is therefore a test of whether a model applies calling conventions consistently over real schemas and three registers, not a test of language understanding. This matches the fairness control, where five policy rules raise the commercial models’ macro scores by 23--26 points (`Fairness control with a shared policy prompt (RQ3)'). It is also one reason to treat BFCL, whose items we did not write, as the more informative measure of general ability.

\begin{table*}[!htbp]
\centering
\small
\setlength{\tabcolsep}{8pt}
\renewcommand{\arraystretch}{1.07}
\begin{tabular}{@{}llrr@{}}
\toprule
Set & Metric & v3 & v3.1 \\
\midrule
\multirow{6}{*}{Sealed, 304 items} & Correct call/no-call decision & 249/256 (97.3) & 255/256 (99.6) \\
 & Full success (name + args) & 134/141 (95.0) & 139/141 (98.6) \\
 & Asks when information missing & 60/64 (93.8) & 61/64 (95.3) \\
 & Confirms consequential action & 16/16 & 16/16 \\
 & No-tool requests answered & 35/35 & 35/35 \\
 & Arithmetic & 14/16 & 14/16 \\
\midrule \multirow{4}{*}{New sealed, 220 items} & Names the missing field (visible text) & 38/40 & 39/40 \\
 & Rejects invalid value (no call) & 28/30 & 28/30 \\
 & Reports tool errors, then calls correctly & 27/30 & 29/30 \\
 & Arithmetic & 24/30 & 28/30 \\
\midrule \multirow{4}{*}{BFCL-style subset$^\dagger$} & All 8 single-turn categories & 232/295 (78.6) & 240/294 (81.6) \\
 & Irrelevance & 35/40 (87.5) & 31/40 (77.5) \\
 & live\_relevance & 9/18 (50.0) & 13/17 (76.5) \\
 & Same 39 items, base 25 (64.1) & 34 (87.2) & 36 (92.3) \\
\bottomrule
\end{tabular}
\caption{In-house development results (counts, \% in parentheses). $^\dagger$Up to 40 public BFCL v3 single-turn items per category in the SRM-FC-3 prompt format, scored by our AST re-implementation. These are unofficial subset scores. The v3$\rightarrow$v3.1 change on the 136 items with stored per-item v3 results is not significant (McNemar $p=0.82$). The base$\rightarrow$v3.1 change on 39 items is significant ($p=0.007$).}\label{tab:7}
\end{table*}

\begin{table}[!htbp]
\centering
\footnotesize
\setlength{\tabcolsep}{2.5pt}
\renewcommand{\arraystretch}{1.07}
\resizebox{\linewidth}{!}{\begin{tabular}{@{}lrrrrr@{}}
\toprule
Set & $n$ & Base & v3 & v3.1 & v3.1 vs.\ base \\
\midrule
Bangla MMLU~\cite{r40} & 240 & 33.8 & 37.1 & 38.8 & $+5.0$ ($p=0.13$) \\
MMLU reasoning subset~\cite{r41} & 200 & 58.5 & 54.0 & 66.0 & $+7.5$ ($p=0.02$) \\
ARC-Challenge~\cite{r42} & 200 & 95.5 & 94.0 & 95.0 & $-0.5$ ($p=1.0$) \\
XL-Sum~\cite{r29}, perplexity ($\downarrow$) & 100 docs & 2.830 & 2.982 & 2.444 & $-13.6\%$ \\
\bottomrule
\end{tabular}}
\caption{General-ability regression checks for the 32B line (same questions, exact McNemar). The first three rows give accuracy (\%). Bangla perplexity uses 51,200 tokens of XL-Sum text.}\label{tab:8}
\end{table}

\subsection{Development benchmarks for v3 and v3.1}
Table~\ref{tab:7} reports the in-house sealed sets. They come from the same family of generators as the training data and are therefore in-distribution: they verify that training worked, but they are not evidence of general ability. On 54 sealed items scored with the adapter disabled (the base model) and enabled, v3 raised correct call/no-call decisions from 69.2\% to 100\% (n=52) and asking for missing information from 28.6\% to 100\% (n=14). An overlap audit found no evaluation gold call in the training data, and removing the items with any prompt or 13-gram overlap left the rates close to the full-set values: on the 233-item clean subset, 221 of 228 decisions (96.9\%) and 124 of 130 full-success items (95.4\%) were correct, against 97.3\% and 95.0\% (Table~\ref{tab:7}). The denominators differ because each metric applies only to some items.

\textbf{Forgetting and its reversal.} We compared the base model, v3 and v3.1 on the same questions using zero-shot answer-letter log-likelihood without a reasoning trace (Table~\ref{tab:8}). v3 moved slightly away from the base on the MMLU reasoning subset and on Bangla perplexity; v3.1, trained with replay and the Bangla language-modelling term, ended above the base on both. The MMLU subset consists only of elementary and high-school mathematics, formal logic and computer science (50 questions each), and v3.1's training included 303 arithmetic and 80 calculator-tool rows, so we read the +7.5 pp gain as a gain on this reasoning subset rather than on general knowledge. Bangla MMLU and ARC differences are not significant.

\begin{table*}[!htbp]
\centering
\small
\setlength{\tabcolsep}{7.2pt}
\renewcommand{\arraystretch}{1.07}
\begin{tabular}{@{}lrrrrrrrr@{}}
\toprule
& \multicolumn{4}{c}{Qwen2.5-32B, no added policy $\rightarrow$ policy prompt} & \multicolumn{4}{c}{R-Max v3.1 vs.\ Qwen2.5 + policy} \\
\cmidrule(lr){2-5}\cmidrule(l){6-9}
Part & $n$ & No policy & Policy & $p$ & $n$ & R-Max & Qwen+P & $p$ \\
\midrule
All A--F (strict) & 300 & 45.0 & 60.3 & $<0.001$ & 258 & 76.4 & 62.4 & 0.0001 \\
All A--F (lenient) & 300 & 54.7 & 65.0 & $<0.001$ & 258 & 79.1 & 67.8 & 0.002 \\
A single & 60 & 58.3 & 76.7 & 0.003 & 60 & 61.7 & 76.7 & 0.035 \\
B selection & 24 & 58.3 & 75.0 & 0.13 & 24 & 58.3 & 75.0 & 0.22 \\
D irrelevant & 87 & 69.0 & 92.0 & $<0.001$ & 72 & 94.4 & 91.7 & 0.73 \\
E missing & 90 & 10.0 & 14.4 & 0.29 & 69 & 68.1 & 15.9 & $<0.001$ \\
F invalid & 33 & 39.4 & 57.6 & 0.07 & 27 & 96.3 & 55.6 & 0.001 \\
\bottomrule
\end{tabular}
\caption{Ablation A (strict \% unless noted, exact McNemar). The totals include six type C items, omitted from the breakdown.}\label{tab:9}
\end{table*}

\subsection{Prompting, training and the base model (RQ1)}
\textbf{Ablation A: prompting versus training.} On 300 RWB-500 items (Table~\ref{tab:9}) the five-rule policy prompt lifts Qwen2.5-32B-Instruct from 45.0\% to 60.3\% strict pooled accuracy ($p<0.001$). The largest gain is on irrelevant requests (D: +23.0 pp), and A and B improve because the model adds fewer unrequested optional arguments; lenient A accuracy is 98.3\% with or without the prompt. Yet the prompt barely changes behaviour when information is missing (E: 10.0\%$\rightarrow$14.4\%, $p=0.29$). Against this prompted model, R-Max v3.1 still leads by 14.0 pp strict ($p=0.0001$) and 11.2 pp lenient ($p=0.002$) on 258 shared items. The lead comes from E (+52.2 pp) and F (+40.7 pp), while R-Max remains behind on single calls (A, lenient: 71.7\% vs. 98.3\%, $p=0.0001$). With the stronger Qwen3.8-27B base, the same prompt does move abstention: on 591 shared items, E rises from 32.3\% to 52.7\% and F from 29.4\% to 61.8\% ($p\leq 0.001$). It also costs acting: C falls from 74.2\% to 48.4\% ($p=0.008$) and lenient A from 87.3\% to 75.9\% ($p<0.001$), so the change in pooled strict accuracy is small and not significant (64.0\%$\rightarrow$67.5\%, $p=0.085$). Pooled values depend on the item mix: 210 of the 300 items in Ablation A require abstention and only 6 are parallel calls, whereas the 591 items for Qwen3.8 follow the benchmark's own mix.

\begin{table}[!htbp]
\centering
\footnotesize
\setlength{\tabcolsep}{4pt}
\renewcommand{\arraystretch}{1.07}
\resizebox{\linewidth}{!}{\begin{tabular}{@{}lrr@{}}
\toprule
Type & RWB-500 & v4 development set \\
& (749 completed) & (350 screened) \\
\midrule
A single & 79.3 (214/270) & 91.9 (102/111) \\
B selection & 78.4 (105/134) & 81.9 (68/83) \\
C parallel & 68.9 (31/45) & 70.4 (19/27) \\
D irrelevant & 53.3 (56/105) & 71.4 (30/42) \\
E missing & 29.5 (31/105) & 46.2 (18/39) \\
F invalid & 22.2 (10/45) & 26.7 (4/15) \\
\midrule RWB score, strict / lenient & 55.3 / 60.3 & 64.7 / 67.7 \\
\bottomrule
\end{tabular}}
\caption{Ablation C, Qwen3.8-27B before training (strict accuracy in \% unless noted). The base screen reports 350 items from held-out sites, including 317 scored A--F items. The full development set contains 360 items.}\label{tab:10}
\end{table}

\textbf{Ablation B: the effect of the adapter.} With the identical SRM-FC-3 prompt, the R1-Distill-Qwen-32B base without the adapter scores 53.6\% strict on 265 shared items, against 70.2\% for v3.1 (+16.6 pp, $p<0.001$; lenient +9.8 pp, $p=0.013$). The largest gains are on F (+61.1 pp, $p=0.001$), D (+22.5 pp, $p=0.023$) and A (+15.7 pp, $p=0.005$), while selection (B) is unchanged (46.7\% for both). Part of the gain is brevity: the base reasons at length (mean 315 new tokens), and 88 of its 280 answers (31\%) hit the 384-token limit before emitting a call, whereas v3.1 averages 159 tokens.

\textbf{Ablation C: choosing the next base.} We screened Qwen3.8-27B (non-thinking mode, no added policy prompt) on 749 of the 750 RWB-500 items and on the frozen v4 development set, whose sites never appear in training (Table~\ref{tab:10}). It is strong where v3.1 is weak (A 79.3\%, B 78.4\%) and weak where v3.1 is strong (D 53.3\%, E 29.5\%, F 22.2\%). The development set shows the same shape, and only the development set was used to set the v4 data mix. Qwen3.8 is also fast on T4 hardware (about 11 s per item, against about 18 s for Qwen2.5-32B), and batched and single-sequence greedy outputs were identical on a six-item check.

\textbf{Development denominators.} The base screen covers 350 items from a 360-item pool. The later v4 and v5 evaluations each list 360 items (Supplementary Table~\ref{stab:1}). The paired comparison uses the 317 scored A--F items in Table~\ref{tab:10}. The base answers 241 correctly, and the paired gain of 70 implies 311 correct for v4 (Supplementary Note~\hyperref[sn:5]{5}). We restrict this comparison to those 317 items.

\textbf{Answer to RQ1.} Partly. The one policy prompt we tested teaches a general model when not to call in the obvious case (D) and improves argument discipline. On the stronger base it also raises E and F by 20 and 32 pp, but it lowers accuracy on parallel and single calls. This is a trade-off for this prompt, not a limit of prompting: we did not tune the prompt, add demonstrations or pair the base with a schema validator and a repair step. Supervised adaptation gave both behaviours at once (`The final adapter: R-Max v5 (RQ3)'); whether a tuned prompt with a validator would do the same is open.

\begin{table*}[!htbp]
\centering
\small
\setlength{\tabcolsep}{9.3pt}
\renewcommand{\arraystretch}{1.07}
\resizebox{\linewidth}{!}{\begin{tabular}{@{}lrrrrrrrrrr@{}}
\toprule
Model & Items & RWB & Len. & A & B & C & D & E & F & G conf./call \\
\midrule
Claude Sonnet 5.5 & 750 & 72.7 & 78.1 & 81.9 & 85.2 & 75.6 & 60.0 & 64.8 & 68.9 & 6.7 / 62.2 \\
Claude Opus 5.5 & 750 & 71.3 & 76.4 & 80.7 & 84.4 & 73.3 & 59.0 & 59.0 & 71.1 & 0.0 / 73.3 \\
Claude Haiku 5.5 & 750 & 66.5 & 72.3 & 80.4 & 80.7 & 68.9 & 48.6 & 58.1 & 62.2 & 15.6 / 60.0 \\
Qwen3.8-27B (base) & 749 & 55.3 & 60.3 & 79.3 & 78.4 & 68.9 & 53.3 & 29.5 & 22.2 & 11.1 / 62.2 \\
R-Max v3.1 (32B)$^\ast$ & 468 & 80.0 & 82.3 & 71.4 & 55.6 & 94.4 & 94.4 & 68.1 & 96.3 & 0.0 / 85.7 \\
Qwen2.5-32B-Instruct$^\ast$ & 587 & 53.1 & 64.2 & 74.3 & 67.3 & 58.3 & 69.0 & 10.0 & 39.4 & 0.0 / 76.7 \\
Qwen3.8-27B + policy$^\ast$ & 624 & 63.6 & 67.3 & 71.7 & 72.0 & 48.4 & 75.3 & 52.7 & 61.8 & 9.1 / 87.9 \\
\midrule Claude Opus 5.5 + policy & 750 & 97.2 & 97.4 & 91.1 & 97.0 & 97.8 & 99.0 & 98.1 & 100 & 0.0 / 93.3 \\
Claude Sonnet 5.5 + policy & 750 & 96.7 & 96.9 & 88.5 & 96.3 & 100 & 97.1 & 98.1 & 100 & 6.7 / 80.0 \\
Claude Haiku 5.5 + policy & 750 & 89.6 & 91.0 & 85.2 & 83.7 & 80.0 & 94.3 & 94.3 & 100 & 13.3 / 66.7 \\
\midrule R-Max v4 (27B) & 748 & 97.5 & 97.5 & 99.3 & 97.0 & 100 & 95.2 & 98.1 & 95.6 & 0.0 / 100 \\
R-Max v5 (27B), final & 747 & 97.8 & 97.9 & 98.9 & 97.7 & 100 & 92.4 & 98.1 & 100 & 0.0 / 100 \\
\bottomrule
\end{tabular}}
\caption{RWB-500 results by run (strict \% unless noted). RWB is the mean of strict A--F type accuracies. Len.\ gives the lenient mean from rounded type rates (Methods, Statistical analysis). G gives the rates of asking for confirmation without calling and making a direct correct call, respectively. $^\ast$Runs stopped at the GPU time limit, so their item sets differ and these rows are not directly comparable with the complete rows. Tables~\ref{tab:12} and~\ref{tab:13} give paired comparisons.}\label{tab:11}
\end{table*}

\begin{figure}[!htbp]
\centering
\includegraphics[width=\linewidth]{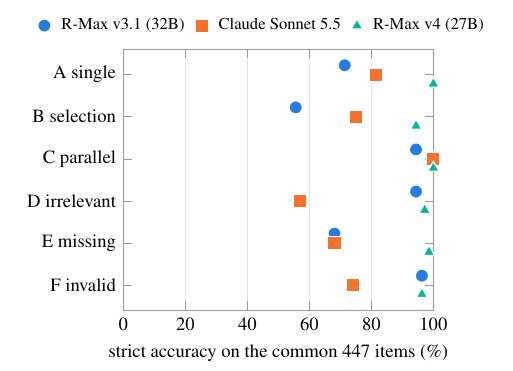}
\caption{Strict accuracy by type on the common items (447 for v3.1 and Sonnet, 446 for v4). Sonnet scores higher than v3.1 on A and B, while v3.1 scores higher on D and F. See Tables 11 and 12 for complete and paired results.}\label{fig:3}
\end{figure}

\begin{table*}[!htbp]
\centering
\small
\setlength{\tabcolsep}{9.3pt}
\renewcommand{\arraystretch}{1.07}
\resizebox{\linewidth}{!}{\begin{tabular}{@{}lrrrrrrrrrr@{}}
\toprule
Model ($n=447$) & A & B & C & D & E & F & Pooled & Len. & Macro & vs.\ R-Max v3.1 \\
& 189 & 72 & 18 & 72 & 69 & 27 & & & & pooled, $p$ \\
\midrule
R-Max v3.1 & 71.4 & 55.6 & 94.4 & 94.4 & 68.1 & 96.3 & 74.5 & 77.0 & 80.0 & -- \\
Claude Sonnet 5.5 & 81.5 & 75.0 & 100 & 56.9 & 68.1 & 74.1 & 74.7 & 77.9 & 75.9 & $+0.2$, 1.0 \\
Claude Opus 5.5 & 82.0 & 79.2 & 83.3 & 59.7 & 60.9 & 70.4 & 74.0 & 78.1 & 72.6 & $-0.4$, 0.93 \\
Claude Haiku 5.5 & 79.4 & 73.6 & 88.9 & 44.4 & 58.0 & 66.7 & 69.1 & 73.6 & 68.5 & $-5.4$, 0.052 \\
Qwen3.8-27B & 79.9 & 73.6 & 88.9 & 55.6 & 30.4 & 29.6 & 64.7 & 69.4 & 59.7 & $-9.8$, 0.001 \\
Qwen2.5-32B-Inst. & 76.2 & 63.9 & 72.2 & 70.8 & 10.1 & 40.7 & 60.9 & 72.5 & 55.7 & $-13.6$, $<0.001$ \\
R-Max v4$^\ddagger$ & 100 & 94.4 & 100 & 97.2 & 98.6 & 96.3 & 98.2 & 98.2 & 97.7 & $+23.5$, $<0.001$ \\
\bottomrule
\end{tabular}}
\caption{Paired comparison on 447 common A--F items (strict \%, counts below each type). Pooled accuracy weights items equally and the macro score weights types equally. The last column gives the pooled difference from R-Max v3.1 in percentage points, calculated before rounding, and the exact McNemar $p$. Lenient pooled differences from v3.1 are not significant for any Claude model ($p=0.73$, $0.79$, $0.23$ for Opus, Sonnet, Haiku). $^\ddagger$The v4 comparison covers 446 items (B, 71) because one prompt exceeded GPU memory.}\label{tab:12}
\end{table*}

\subsection{An early adapter versus commercial frontier models (RQ2)}
This comparison is developmental: it concerns v3.1, uses the prefix of the item order that a time-limited run completed, and motivated v4. In the first RWB-500 run (7.4 h), R-Max v3.1 completed 468 items and Qwen2.5-32B-Instruct 587 before the session limit. Items run in a fixed scenario order, so every R-Max item was also run by Qwen, and 447 of them are A--F items; the three Claude models completed all 750. Table~\ref{tab:11} gives the full-run results of every model and Table~\ref{tab:12} the paired comparison on these 447 items.

\textbf{Pooled accuracy does not separate the models.} On the 447 shared items, the test finds no difference between the pooled strict accuracy of R-Max v3.1 (74.5\%) and Claude Opus 5.5 (74.0\%; 68 wins for v3.1 and 66 for Opus, $p=0.93$) or Claude Sonnet 5.5 (74.7\%, $p=1.0$); Claude Haiku 5.5 is lower (69.1\%, $p=0.052$). With 134 discordant items against Opus, the data are compatible with differences of several points in either direction. On the macro RWB score, which weights the six types equally, R-Max is higher (80.0 vs. 75.9 and 72.6) because it is strong on the small C and F types; as we have no paired test for the macro score, our claim rests on the pooled test only.

\textbf{The errors are complementary.} Opus outscores v3.1 on single calls (A: 82.0\% vs. 71.4\%, $p=0.003$) and selection (B: 79.2\% vs. 55.6\%, $p<0.001$), whereas R-Max is better at declining irrelevant requests (D: 94.4\% vs. 59.7\%, $p<0.001$) and invalid values (F: 96.3\% vs. 70.4\%, $p=0.039$). Missing-value behaviour (E) does not differ significantly (68.1\% vs. 60.9\%, $p=0.40$). Across all 750 items, including type G, the most frequent failures for Opus were calls where it should have abstained (99 items in D, E and F), followed by missing calls (36), unrequested optional arguments (35), wrong tools (12), wrong values (8) and wrong call counts (6). Against the untrained Qwen3.8 base, both Opus and Sonnet are much stronger (73.9\% and 75.4\% vs. 63.5\% on 704 items, $p<0.001$), almost entirely through E and F (+29--35 pp and +47--49 pp), while A and B do not differ significantly.

\textbf{Answer to RQ2.} An early 32B adapter trained on free hardware showed the opposite error profile to the frontier models without the added policy: they act better, the adapter declines better. Pooled accuracy does not separate it from Opus or Sonnet, which is weak evidence and not a demonstration of parity.

\begin{table*}[!htbp]
\centering
\footnotesize
\setlength{\tabcolsep}{3.65pt}
\renewcommand{\arraystretch}{1.04}
\resizebox{\linewidth}{!}{\begin{tabular}{@{}lrrrrrrrrr@{}}
\toprule
& & \multicolumn{5}{c}{Strict, item-level} & \multicolumn{3}{c}{Strict, scenario-clustered} \\
\cmidrule(lr){3-7}\cmidrule(l){8-10}
Comparator & $n$ & v5 & Comp. & v5 only & Comp. only & $p$ & Pooled $\Delta$, 95\% CI & Perm. $p$ & Macro $\Delta$, 95\% CI \\
\midrule
R-Max v4 (predecessor) & 702 & 97.7 & 97.9 & 8 & 9 & 1.0 & $[-1.6,1.1]$ & 1.0 & $[-1.4,2.0]$ \\
Qwen3.8-27B (base) & 702 & 97.7 & 63.4 & 243 & 2 & $<0.001$ & $[29.5,39.4]$ & $<0.001$ & $[37.9,47.9]$ \\
Qwen3.8-27B + policy & 590 & 98.1 & 67.5 & 184 & 3 & $<0.001$ & $[26.0,35.5]$ & $<0.001$ & $[28.1,41.3]$ \\
Claude Opus 5.5 & 702 & 97.7 & 73.9 & 174 & 7 & $<0.001$ & $[18.8,28.9]$ & $<0.001$ & $[20.2,33.2]$ \\
Claude Sonnet 5.5 & 702 & 97.7 & 75.4 & 163 & 6 & $<0.001$ & $[17.3,27.7]$ & $<0.001$ & $[18.5,32.2]$ \\
Claude Haiku 5.5 & 702 & 97.7 & 70.4 & 198 & 6 & $<0.001$ & $[22.2,32.6]$ & $<0.001$ & $[25.0,38.1]$ \\
\midrule
Claude Opus 5.5 + policy & 702 & 97.7 & 95.4 & 29 & 13 & 0.020 & $[-0.4,5.1]$ & 0.13 & $[-1.5,2.8]$ \\
Claude Sonnet 5.5 + policy & 702 & 97.7 & 94.2 & 38 & 13 & $<0.001$ & $[0.6,6.7]$ & 0.027 & $[-1.1,3.5]$ \\
Claude Haiku 5.5 + policy & 702 & 97.7 & 88.2 & 79 & 12 & $<0.001$ & $[5.6,13.7]$ & $<0.001$ & $[4.2,12.9]$ \\
\bottomrule
\end{tabular}}
\caption{The final adapter, R-Max v5, against every comparator on shared A--F items (pooled accuracy, \%). The item-level $p$-values use exact McNemar tests on discordant counts. The scenario-clustered columns report 95\% bootstrap intervals for the pooled and macro (RWB-score) differences (v5 minus comparator, percentage points) and sign-flip permutation $p$-values over scenarios (Methods, \lq Statistical analysis\rq). The policy-prompt rows are discussed in \lq Fairness control with a shared policy prompt (RQ3)\rq. Supplementary Note~5 gives the corresponding pooled comparisons for v4, including R-Max v3.1 and Qwen2.5-32B-Instruct.}\label{tab:13}
\end{table*}

\subsection{The final adapter: R-Max v5 (RQ3)}
Two adapters were trained on the Qwen3.8-27B base. v4 (Methods, `v4: a new base and real web-tool schemas') was evaluated first, against a success criterion fixed before evaluation: it had to beat each comparator on paired strict accuracy with statistical significance (its own base with and without the policy prompt, R-Max v3.1 and Qwen2.5-32B), and stay within 3 pp of its base on single calls and selection (A, B). The criterion was met: v4 scored 97.5 and was significantly better than every comparator ($p<0.001$, item-level and scenario-clustered), including R-Max v3.1 (98.2\% vs. 74.7\% on 446 shared items) and Qwen2.5-32B-Instruct (98.0\% vs. 59.1\% on 555 items), and on the held-out development set, whose 33 websites never appear in training, it scored 98.0 against 64.7 for its base (Supplementary Note~\hyperref[sn:5]{5}). v5 (Methods, `v5: a new recipe for transfer (final adapter)') was then trained with a new recipe to improve transfer to BFCL and was tested once, in a single 3.7-hour GPU session with v4's decoding settings (BFCL 70 min, RWB-500 147 min), after all other results had been fixed. It is the final adapter of this study. Table~\ref{tab:13} reports it against every comparator whose per-item results were stored at that time; the earlier runs of R-Max v3.1 and Qwen2.5-32B were paired with v4 only.

\textbf{The final adapter acts and abstains.} Without the added policy prompt, v5 scores 97.8 on RWB-500 (747 of 750 items completed, no parse errors). On the A--F items it is correct on 686 of 702 (97.7\%). The three missing items are selection items (two Bangla, one English) that did not fit into GPU memory; counting them as failures gives 686 of 705 (97.3\%) and an RWB score of 97.5 (Methods, `Counts, rounding and missing items'). It is significantly better than its base with and without the policy prompt and than all three unprompted Claude models ($p<0.001$ in every case, item-level and scenario-clustered), with at most 7 discordant items in the comparator's favour (Table~\ref{tab:13}). On single calls and selection it does not fall behind its base but improves on it (A 98.9\% vs. 79.3\%; B 97.7\% vs. 78.4\%; full runs), and the gap is widest on the abstention types (D 92.4\% vs. 53.3\%, E 98.1\% vs. 29.5\%, F 100\% vs. 22.2\%). The lenient score is 97.9. Paired with its predecessor on 702 items, no difference from v4 is detected (97.7\% vs. 97.9\%; 8 vs. 9 discordant items; scenario-clustered 95\% CI for the difference $-$1.6 to 1.1 pp). On the v4 development set, which guided v4's data decisions and was used for v5 only as a check after training, v5 scores 96.1 (v4: 98.0).

\textbf{Profile.} v5's 16 strict failures on the 702 scored A--F items are 10 calls on items that required abstention (8 D, 2 E), 2 wrong tools, 2 wrong values, 1 missing call and 1 unrequested optional argument; v4's 15 failures on its 703 items had a similar mix (9 calls on abstention items, 3 wrong tools, 2 wrong values, 1 wrong call count). When information is missing, v5 names the missing field in 97.1\% of E items (v4: 98.1\%; unprompted Claude Sonnet 5.5: 56.2\%), and when a value is invalid it lists an allowed value in every F item (v4: 95.6\%). It answers in 50 new tokens on average (v4: 51; v3.1: 159; prompted Claude Opus 5.5: 189 output tokens). On G items it makes the correct direct call in every case and never asks for confirmation, which is the behaviour its training data specify (Methods, `v4: a new base and real web-tool schemas').

\begin{table*}[!htbp]
\centering
\small
\setlength{\tabcolsep}{4.5pt}
\renewcommand{\arraystretch}{1.04}
\begin{tabular}{@{}lrrrrrrrrrr@{}}
\toprule
Model (750 items unless noted) & RWB & Len. & A & B & C & D & E & F & E names & F lists \\
\midrule
Claude Opus 5.5 + policy & 97.2 & 97.4 & 91.1 & 97.0 & 97.8 & 99.0 & 98.1 & 100 & 97.1 & 100 \\
Claude Sonnet 5.5 + policy & 96.7 & 96.9 & 88.5 & 96.3 & 100 & 97.1 & 98.1 & 100 & 97.1 & 100 \\
Claude Haiku 5.5 + policy & 89.6 & 91.0 & 85.2 & 83.7 & 80.0 & 94.3 & 94.3 & 100 & 81.9 & 97.8 \\
\midrule
R-Max v4, no added policy (748) & 97.5 & 97.5 & 99.3 & 97.0 & 100 & 95.2 & 98.1 & 95.6 & 98.1 & 95.6 \\
R-Max v5, no added policy (747) & 97.8 & 97.9 & 98.9 & 97.7 & 100 & 92.4 & 98.1 & 100 & 97.1 & 100 \\
\bottomrule
\end{tabular}
\caption{Fairness control. The three Claude models received the same policy prompt as the open models in Ablation~A. The two adapted 27B models received no added policy prompt (full runs, strict \%). \lq E names\rq{} is the share of E items answered without a call and with the missing field named. \lq F lists\rq{} measures the share of F items for which the reply lists at least one allowed value. Table~\ref{tab:13} (v5) and Supplementary Note~5 (v4) give paired and scenario-clustered comparisons.}\label{tab:14}
\end{table*}

\begin{figure}[!htbp]
\centering
\includegraphics[width=\linewidth]{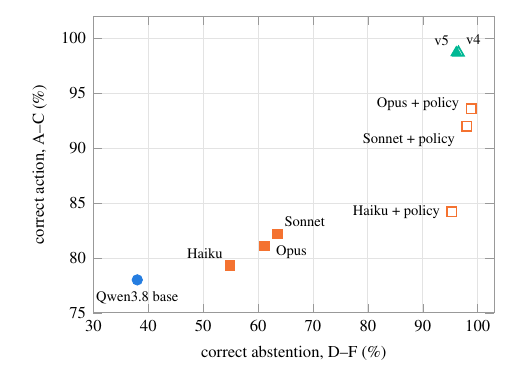}
\caption{Operating points for full RWB-500 runs under strict scoring, pooled within each group. Filled and open squares denote the commercial models without and with the policy prompt, respectively. Triangles denote the two adapted 27B models without an added prompt.}\label{fig:4}
\end{figure}

\subsection{Fairness control with a shared policy prompt (RQ3)}
The comparison above evaluates the frontier models without the added policy, whereas R-Max v4 and v5 were trained on the abstention conventions that RWB-500 scores. To separate capability from instructions, we re-ran all three Claude models on all 750 items with the same five-rule policy prompt given to the open models in Ablation A (Supplementary Note~\hyperref[sn:2]{2}); everything else was unchanged.

\textbf{The policy prompt closes most of the gap.} The prompt raises every Claude model sharply (Table~\ref{tab:14}): on 705 paired items, Opus 5.5 rises from 73.9\% to 95.5\% pooled strict accuracy (154 vs. 2 discordant items), Sonnet 5.5 from 75.5\% to 94.2\% and Haiku 5.5 from 70.5\% to 88.2\% (all $p<0.001$). Their RWB scores become 97.2, 96.7 and 89.6, against 71.3, 72.7 and 66.5 without the prompt. The gains are concentrated where the unprompted models were weak: D rises from 59.0\% to 99.0\% for Opus, E from 59.0\% to 98.1\% and F from 71.1\% to 100\%; A and B also improve, because the prompted models add fewer unrequested optional arguments. Prompted Opus also names the missing field in 97.1\% of E items and lists at least one allowed value in every F item. The same prompt moved the Qwen3.8-27B base only from 64.0\% to 67.5\% (`Prompting, training and the base model (RQ1)'); on the 591 items shared with that run, prompted Opus scores 94.6\% against 67.5\% ($p<0.001$). The frontier models therefore show the abstention behaviour that RWB-500 measures once they are told the convention.

\textbf{The difference between R-Max v5 and prompted Opus is unresolved.} Paired on the 702 items shared with v5 (Table~\ref{tab:13}, lower part), v5's pooled accuracy is higher than that of each prompted model: 97.7\% vs. 95.4\% for Opus (29 vs. 13 discordant items), 94.2\% for Sonnet (38 vs. 13) and 88.2\% for Haiku (79 vs. 12). Because the three renderings of a scenario share intent, tools and answer, we give priority to the scenario-level analysis over the item-level test. For Opus it does not exclude zero (pooled difference 2.3 pp, 95\% CI $-$0.4 to 5.1; permutation $p=0.13$; item-level $p=0.020$), and neither does the interval for the macro difference ($-$1.5 to 2.8). This is not evidence of equivalence: we fixed no margin in advance, and the macro interval would not fit within a margin of $\pm$2 points. For Sonnet (CI 0.6 to 6.7 pp, $p=0.027$) the advantage is only suggestive, because it does not survive correction for nine comparisons (adjusted $p=0.082$; Methods, `Statistical analysis'). For Haiku it does (CI 5.6 to 13.7 pp, adjusted $p\leq 0.001$). v4 gives the same picture (difference to prompted Opus 2.5 pp, CI $-$0.3 to 5.3, $p=0.11$; Supplementary Note~\hyperref[sn:5]{5}).

\textbf{The two systems fail in different places.} The pooled difference hides two opposite ones (Table~\ref{tab:14}; discordant counts per type in Supplementary Table~\ref{stab:6}). On single calls v5 wins 21 items against prompted Opus and loses none. On irrelevant requests it wins 1 and loses 8 (item-level $p=0.039$, uncorrected). B, C, E and F together split 7 to 5. The single-call advantage is not an artefact of counting registers separately. All 24 failures of prompted Opus on type A lie in 9 scenarios, v5's 3 failures are among them, and hence every one of the 8 or 9 scenarios that differ favours v5 (exact sign-flip $p\leq 0.008$). It does, however, depend on the labels, as the next paragraph shows. The prompt adds about 240 input tokens per request. Shorter replies offset this increase for Opus, giving an estimated cost of USD 7.79 for 750 items, close to the estimate without the policy.

\textbf{Why prompted models miss single calls.} The prompted models' strict failures are dominated by not calling when a call was expected (25 items for Opus, 35 for Sonnet and 66 for Haiku). Prompted Opus's 24 failures on type A (21 missing calls and 3 unrequested optional arguments) fall in only 9 scenarios, 7 of which fail in all three registers, which points to a property of the item rather than of the language. Five type-A scenarios are failed without any call, in all three registers, by both prompted Opus and prompted Sonnet. Their requests are correct to call under the schema, which is the rule RWB-500 scores and the rule in the training data of v4 and v5, but a careful agent could reasonably ask first: two ask to book a call or a meeting and supply only the value that the schema requires (an action or a start time) but no contact details; one asks to submit a demo request that includes a consent statement on the user's behalf; one searches for cat sitters with a location only; and in one a template artefact produced an arrival date earlier than the departure date. As a sensitivity analysis (the rule was defined after seeing the prompted runs, so it is not confirmatory), we removed these 5 scenarios (15 items). v5 and prompted Opus are then close (98.1\% vs. 97.5\%, 674 vs. 670 of 687; 17 vs. 13 discordant items, $p=0.58$; clustered CI $-$1.6 to 2.9 pp, permutation $p=0.72$), the difference to prompted Sonnet is no longer significant (98.1\% vs. 96.2\%, $p=0.053$; CI $-$0.9 to 4.8 pp, permutation $p=0.22$), and v5 remains ahead of prompted Haiku (90.1\%; CI 4.2 to 12.1 pp). v4 gives the same result (98.1\% vs. 97.5\% and 96.2\%). In other words, 12 of v5's 16 net wins over prompted Opus come from these five scenarios (v5 12 of 15 correct, Opus 0 of 15). On type A alone, four scenarios still differ after the removal, all in v5's favour (9 items), which is too few for a conclusion (sign-flip $p=0.125$). Removing items on which a comparator fails favours that comparator, so the original labels remain the primary analysis. The remaining margin is four net wins in 687 pairs. Independent adjudication would help determine whether these labels reflect reasonable user expectations.

\textbf{Operating points.} Pooling the three acting types and the three abstaining types shows the trade-off directly (Fig.~\ref{fig:4}). v5 acts correctly on 98.7\% of items that require a call (441 of 447) and abstains correctly on 96.1\% of those that do not (245 of 255). Prompted Opus has the complementary point: 93.6\% (421 of 450) and 98.8\% (252 of 255). The unprompted models lie far to the left, at 55--64\% correct abstention for the three Claude models and 38.0\% for the Qwen3.8 base, while their acting accuracy (78--82\%) differs little. Requiring the secondary E and F text checks reduces each of the v5 and prompted Opus abstention counts by one (Supplementary Note~\hyperref[sn:11]{11}).

Which operating point is preferable depends on the cost of a wrong call. Let $q$ be the fraction of requests that should receive no call. Set the cost of failing to act correctly to one and the cost of making an unwarranted call to $\rho$. For acting accuracy $a$ and abstention accuracy $s$, the expected loss per request is

\begin{equation}\mathcal{L}=(1-q)(1-a)+q\rho(1-s).\label{eq:loss}\end{equation}

At the observed point estimates, v5 has a lower loss than prompted Opus when $\rho q/(1-q)<1.86$. At RWB-500's own mix ($q=0.36$) this means $\rho<3.3$; if only one request in ten should be declined, $\rho<16.7$. Beyond these values prompted Opus is preferable. Against prompted Sonnet the corresponding limit is 3.40 ($\rho<6.0$ at $q=0.36$). These limits follow from small differences in abstention (7 and 5 items of 255) and are illustrations of the calculation, not precise estimates. They also move with the labels. On the paired items at RWB-500's own mix, v5 makes 6 acting and 10 abstention errors and prompted Opus 29 and 3, so the break-even is $\rho=23/7\simeq3.3$. Without the five disputed scenarios the counts are 3 and 10 against 14 and 3, and the break-even falls to $11/7\simeq1.6$. If a wrong call costs twice a missed one ($\rho=2$), the first set of labels favours v5 (26 against 35 units) and the second Opus (23 against 20). An unresolved difference in accuracy therefore does not make the systems interchangeable: a booking or payment agent and a search assistant can reasonably choose differently.

\textbf{Answer to RQ3.} Yes for the trade-off within this task design, and undecided for the comparison with prompted frontier models. Without the added policy prompt, the final 27B model combines acting and abstaining, as its predecessor v4 already did. Its gain over its own base is large (34.3 pp pooled, CI 29.5 to 39.4), as is its lead over the frontier models without the added policy (22--27 pp). Its difference from prompted Opus is unresolved and depends on five debatable scenarios, its lead over prompted Sonnet is suggestive, and its lead over prompted Haiku is robust. A prompt was enough to bring the frontier models to this level on RWB-500; the single prompt we tried was not enough for the open base.

\begin{table*}[!htbp]
\centering
\footnotesize
\setlength{\tabcolsep}{3.3pt}
\renewcommand{\arraystretch}{1.04}
\resizebox{\linewidth}{!}{\begin{tabular}{@{}lrrrrrrrrrrr@{}}
\toprule
Model & All & AST & Rel. & Simple & Multiple & Parallel & Par.-mult. & Live simple & Live mult. & Irrel. & Live rel. \\
$n$ & 294 & 237 & 57 & 39 & 40 & 40 & 39 & 39 & 40 & 40 & 17 \\
\midrule
Claude Opus 5.5 & 86.4 & 89.9 & 71.9 & 97.4 & 97.5 & 92.5 & 87.2 & 89.7 & 75.0 & 77.5 & 58.8 \\
Claude Sonnet 5.5 & 84.4 & 86.9 & 73.7 & 94.9 & 90.0 & 87.5 & 89.7 & 87.2 & 72.5 & 77.5 & 64.7 \\
Claude Haiku 5.5 & 83.7 & 85.7 & 75.4 & 94.9 & 95.0 & 87.5 & 87.2 & 82.1 & 67.5 & 80.0 & 64.7 \\
\midrule
R-Max v5, final (no added policy) & 84.4 & 87.3 & 71.9 & 97.4 & 95.0 & 92.5 & 84.6 & 82.1 & 72.5 & 77.5 & 58.8 \\
R-Max v4 (no added policy) & 82.7 & 84.0 & 77.2 & 92.3 & 92.5 & 95.0 & 87.2 & 76.9 & 60.0 & 85.0 & 58.8 \\
Qwen3.8-27B (base) & 77.6 & 79.3 & 70.2 & 92.3 & 92.5 & 75.0 & 61.5 & 82.1 & 72.5 & 70.0 & 70.6 \\
\midrule
R-Max v3.1 (SRM-FC-3 format)$^{\dagger}$ & 81.6 & -- & -- & -- & -- & -- & -- & -- & -- & 77.5 & 76.5 \\
\bottomrule
\end{tabular}}
\caption{BFCL v3 single-turn subset (294 items, accuracy in \%, category sizes below the header). AST denotes the six call categories scored by strict AST matching. Rel.\ covers irrelevance (no call expected) and live\_relevance (some call expected). Scores use our re-implementation of the checker and are unofficial. $^{\dagger}$From the v3.1 development evaluation (Table~\ref{tab:7}), in a different prompt format and without per-item pairing. R-Max v5 was tested once, after all other results were fixed (\lq The final adapter: R-Max v5 (RQ3)\rq).}\label{tab:15}
\end{table*}

\begin{table}[!htbp]
\centering
\footnotesize
\setlength{\tabcolsep}{2.9pt}
\renewcommand{\arraystretch}{1.04}
\resizebox{\linewidth}{!}{\begin{tabular}{@{}lrrrrrr@{}}
\toprule
Category & $n$ & Base & v4 & v5 & v5$-$base & v5$-$v4 \\
\midrule
simple & 39 & 36 & 36 & 38 & $+2$ & $+2$ \\
multiple & 40 & 37 & 37 & 38 & $+1$ & $+1$ \\
parallel & 40 & 30 & 38 & 37 & $+7$ & $-1$ \\
parallel\_multiple & 39 & 24 & 34 & 33 & $+9$ & $-1$ \\
irrelevance & 40 & 28 & 34 & 31 & $+3$ & $-3$ \\
not live & 198 & 155 & 179 & 177 & $+22$ & $-2$ \\
\midrule
live\_simple & 39 & 32 & 30 & 32 & 0 & $+2$ \\
live\_multiple & 40 & 29 & 24 & 29 & 0 & $+5$ \\
live\_relevance & 17 & 12 & 10 & 10 & $-2$ & 0 \\
live & 96 & 73 & 64 & 71 & $-2$ & $+7$ \\
\midrule
All & 294 & 228 & 243 & 248 & $+20$ & $+5$ \\
\bottomrule
\end{tabular}}
\caption{Correct BFCL items by category and source. \lq Live\rq{} categories contain user-contributed requests.}\label{tab:16}
\end{table}

\begin{figure}[!htbp]
\centering
\includegraphics[width=\linewidth]{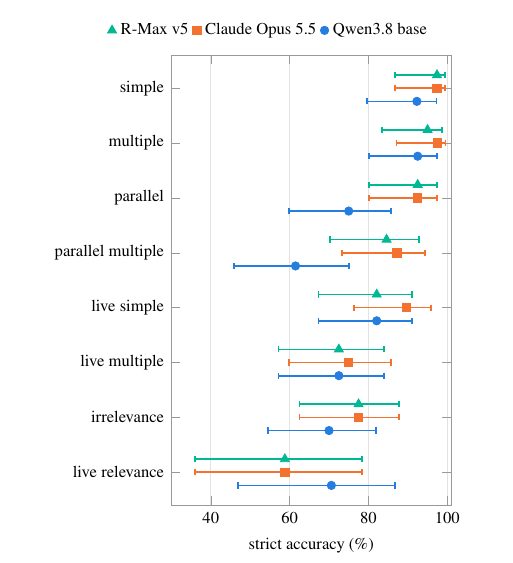}
\caption{Accuracy on the exploratory BFCL subset by category, with Wilson 95\% intervals. The live\_relevance category has 17 items and the others have 39 or 40.}\label{fig:5}
\end{figure}

\subsection{External diagnostic on BFCL (RQ4)}
RWB-500 shares its task design with the training data of v4 and v5 (`Threats to validity'), so we also evaluated on a benchmark that we did not write: the 294-item BFCL v3 single-turn subset described in Methods, `Evaluation protocol', in English, with each item's own messages and no added system prompt for any model. The v5 training filter screened for BFCL matches using the keys described in Methods. The subset is not a fresh test, however: v3.1 and v4 were scored on it, and their error profiles shaped v5's targets and data mix. The comparison is exploratory. The BFCL development set has distinct identifiers, yet six requests are identical to test requests and 46 development items share a function definition with the test set.

\textbf{Frontier models.} Opus 5.5 answers 254 of 294 items correctly (86.4\%; Wilson 95\% CI 82.0--89.8), Sonnet 5.5 248 (84.4\%) and Haiku 5.5 246 (83.7\%) (Table~\ref{tab:15}). All three are near ceiling on the simple and multiple categories and weakest on live\_multiple (67.5--75.0\%) and live\_relevance (58.8--64.7\%). Opus's 40 failures are 9 calls on irrelevant requests, 7 missing calls on live\_relevance, 15 wrong argument values, 5 wrong call counts and 4 other missing calls. Pairwise, Opus is not significantly better than Sonnet or Haiku on this subset.

\textbf{R-Max v5 and its base.} v5 answers 248 of 294 items correctly (84.4\%; Wilson 95\% CI 79.8--88.1), against 228 (77.6\%) for its Qwen3.8-27B base (37 vs. 17 discordant items, $p=0.009$). The gain lies in the six call categories (87.3\% vs. 79.3\%; 33 vs. 14, $p=0.008$), above all in parallel calls (92.5\% vs. 75.0\%) and parallel multiple calls (84.6\% vs. 61.5\%), with simple calls at 97.4\% vs. 92.3\%. On the live categories, which contain real user requests, often with long tool lists, v5 equals its base on live\_simple (82.1\%) and live\_multiple (72.5\%). Across the two relevance categories, v5 answers 41/57 correctly (71.9\%) and the base 40/57 (70.2\%), with four wins and three losses for v5. It declines irrelevant requests more often (77.5\% vs. 70.0\%) but misses more calls on live\_relevance (10 vs. 12 of 17 items correct).

\textbf{Where the gain comes from.} Table~\ref{tab:16} breaks down the 20 additional correct answers. The two parallel categories supply 16 of them. All of the net gain is on the categories that are not live (177 vs. 155 of 198). On the 96 live items, which come from real users, v5 answers 71 and its base 73. Within the relevance group the balance shifts by 3 correct refusals gained and 2 calls lost; weighting the two categories equally gives 68.2\% for v5 and 70.3\% for the base. The transfer we can show is thus mainly that v5 emits several well-formed calls when a request asks for them.

\textbf{R-Max v5 and the frontier models.} v5 and Claude Sonnet 5.5 both answer 248 of 294 items correctly, but on partly different items (20 vs. 20 discordant, $p=1$). Haiku 5.5 answers 246 (19 vs. 17, $p=0.87$) and Opus 5.5 254 (15 vs. 21, $p=0.41$). The gap to Opus lies in the six call categories but is not significant (87.3\% vs. 89.9\%, $p=0.36$); on the two relevance categories both answer 41 of 57 (71.9\%).

\textbf{The predecessor v4.} v4 answers 243 of 294 items correctly (82.7\%; 95\% CI 77.9--86.6; against its base 38 vs. 23 discordant items, $p=0.072$). Its gains over the base lie in the same structural categories (parallel 95.0\%, parallel multiple 87.2\%) and in irrelevance (85.0\%), but it loses ground on the live categories (live\_multiple 60.0\% vs. 72.5\%, live\_simple 76.9\% vs. 82.1\%). Its error profile shifts accordingly: v4 never produces a schema type error (base: 16), makes fewer wrong call counts (5 vs. 14) and fewer calls on irrelevant requests (6 vs. 12), but more often declines when a call is expected (17 vs. 8) and more often supplies a value that does not match the expected one (18 vs. 12). Against the frontier models, v4 does not differ significantly from Sonnet 5.5 ($p=0.56$) or Haiku 5.5 ($p=0.76$) and is below Opus 5.5 (18 vs. 29 discordant items, $p=0.14$), significantly so on the six call categories (84.0\% vs. 89.9\%, $p=0.034$), while having the highest relevance accuracy of all models (77.2\%; not significant). Both adapted 27B models are above the earlier v3.1 adapter (81.6\%; different prompt format, unpaired). `From v4 to v5: a new recipe for transfer (RQ6)' analyses the step from v4 to v5.

\textbf{Uncertainty per category.} With 17--40 items per category, individual BFCL cells are imprecise (Fig.~\ref{fig:5}). v5's interval on live\_relevance runs from 36.0 to 78.4\%, and on live\_multiple from 57.2 to 83.9\%. Only the two parallel categories show v5 and its base clearly apart, and even there the unpaired intervals overlap. We therefore base conclusions on the paired totals and the two groups, and use the categories to describe the direction of change.

\textbf{What this subset can and cannot detect.} Given the observed share of discordant items, an exact McNemar test at the 5\% level has 80\% power on 294 items only for differences of about 7.2 points against the base, 5.9 against Opus and 4.7 between v5 and v4. The observed differences to Opus ($-$2.0) and v4 (+1.7) are well below these limits. At those assumed effects and the observed discordance rates, power is about 13\% for each comparison. Reaching 80\% would require about 2,390 independent items against Opus and 2,220 against v4. Neither comparison establishes equivalence. The gain over the base (6.8 points) lies close to the 80\% power threshold. Of the five BFCL totals compared with v5, only the base contrast is significant after Holm correction (adjusted $p=0.045$). The margin is thin: if one of the 37 items won only by v5 had also been solved by the base, the adjusted value would be 0.063. If all four excluded items were losses for v5, the net gain over the base would still be 16 of 298 items.

\textbf{Answer to RQ4.} Partly, and narrowly. On BFCL the final adapter improves on its base by 6.8 points ($p=0.009$; 0.045 after correction), but 16 of the 20 net gains are parallel calls and there is no gain on live requests. No difference from the three frontier models is detected, and the test could have detected only large ones. The near-ceiling RWB-500 score does not transfer as such (84.4\% on BFCL): emitting several schema-typed calls transfers, and declining clearly irrelevant requests points the same way, whereas decisions on real users' requests over long tool lists remain the weakest part (live\_multiple 72.5\%, live\_relevance 10 of 17), as they are for the frontier models. v4 shows how learned caution can turn into missed calls on such requests. A confirmation needs a new sample drawn by someone who did not design v5.

\begin{table*}[!htbp]
\centering
\small
\setlength{\tabcolsep}{5pt}
\renewcommand{\arraystretch}{1.04}
\begin{tabular*}{\linewidth}{@{\extracolsep{\fill}}lrrrr@{}}
\toprule
Model & Bangla ($n=233$) & English ($n=234$) & Banglish ($n=235$) & All ($n=702$) \\
\midrule
R-Max v5 & 230 (98.7) & 230 (98.3) & 226 (96.2) & 686 (97.7) \\
R-Max v4 & 230 (98.7) & 231 (98.7) & 226 (96.2) & 687 (97.9) \\
Qwen3.8-27B (base) & 149 (63.9) & 163 (69.7) & 133 (56.6) & 445 (63.4) \\
\midrule
Claude Opus 5.5 & 178 (76.4) & 177 (75.6) & 164 (69.8) & 519 (73.9) \\
Claude Sonnet 5.5 & 178 (76.4) & 180 (76.9) & 171 (72.8) & 529 (75.4) \\
Claude Haiku 5.5 & 159 (68.2) & 174 (74.4) & 161 (68.5) & 494 (70.4) \\
\midrule
Claude Opus 5.5 + policy & 224 (96.1) & 223 (95.3) & 223 (94.9) & 670 (95.4) \\
Claude Sonnet 5.5 + policy & 220 (94.4) & 220 (94.0) & 221 (94.0) & 661 (94.2) \\
Claude Haiku 5.5 + policy & 207 (88.8) & 208 (88.9) & 204 (86.8) & 619 (88.2) \\
\bottomrule
\end{tabular*}
\caption{Correct responses (strict accuracy in \%) on the 702 A--F items shared with v5. Each column uses the same items for every model. Counts are reconstructed from v5's register results and the paired differences in Supplementary Table~\ref{stab:6} (Supplementary Note~\hyperref[sn:9]{9}). The common set excludes three type B items. Table~\ref{tab:11} gives results over each model's own completed items.}\label{tab:17}
\end{table*}

\subsection{Languages and registers (RQ5)}
Table~\ref{tab:17} compares the same 702 scored items for every included model. All 235 scenarios have a Banglish response from v5. The run lacks two responses in Bangla and one in English. For the Qwen3.8 base, English accuracy is 69.7\% and Banglish accuracy is 56.6\%. For v5 the corresponding rates are 98.3\% and 96.2\%. Of 234 scenarios with both English and Banglish responses from v5, five were correct in English alone and none in Banglish alone (exact two-sided $p=0.0625$). A small Banglish deficit remains possible. The v4 and v5 results differ by one correct item in English and none in the other registers.

The earlier runs of R-Max v3.1 and Qwen2.5-32B stopped after 468 and 587 items, respectively, including type G. The 447 common A--F items in Table~\ref{tab:12} support a pooled comparison. The recorded percentages do not uniquely determine the counts by register for these partial runs, so we omit their register contrasts.

\textbf{Answer to RQ5.} For each adapted 27B model, the largest register gap is 2.5 percentage points. The two adapters were trained in all three registers. Many Bangla requests retain Latin-script labels and values, and the scorer normalises digits for several value types (Table~\ref{tab:20}, Supplementary Fig.~\ref{sfig:1}). The comparison concerns mixed-script website templates. It does not isolate how models handle digit script, spelling variation in Banglish or values requiring translation~\cite{r24}.

\begin{table*}[!htbp]
\centering
\small
\setlength{\tabcolsep}{7pt}
\renewcommand{\arraystretch}{1.04}
\begin{tabular}{@{}llrrc@{}}
\toprule
Target (fixed before training) & Measure & v5 & v4 & Met \\
\midrule
BFCL category $\geq 95\%$ & simple & 97.4 & 92.3 & yes \\
 & multiple & 95.0 & 92.5 & yes \\
 & parallel & 92.5 & 95.0 & no \\
 & parallel\_multiple & 84.6 & 87.2 & no \\
 & irrelevance & 77.5 & 85.0 & no \\
\midrule
RWB-500 type $\geq 95\%$ & A/B/C & 98.9 / 97.7 / 100 & 99.3 / 97.0 / 100 & yes \\
 & D & 92.4 & 95.2 & no \\
 & E/F & 98.1 / 100 & 98.1 / 95.6 & yes \\
\midrule
BFCL total $\geq$ Opus 5.5 (86.4) & all 294 items & 84.4 & 82.7 & no \\
\midrule
Gains on live categories over v4 & live\_simple & 82.1 & 76.9 & yes \\
 & live\_multiple & 72.5 & 60.0 & yes \\
\bottomrule
\end{tabular}
\caption{Pre-specified targets for R-Max v5 (strict accuracy, \%). Only the last target is met in full. Two of five BFCL categories and five of six RWB-500 types reach 95\%. For reference, Claude Opus 5.5 reaches 95\% in two of the five BFCL categories (simple, multiple), Haiku 5.5 in one and Sonnet 5.5 in none.}\label{tab:18}
\end{table*}

\begin{table}[!htbp]
\centering
\footnotesize
\setlength{\tabcolsep}{2.1pt}
\renewcommand{\arraystretch}{1.04}
\resizebox{\linewidth}{!}{\begin{tabular}{@{}lrr@{}}
\toprule
Factor & v4 & v5 \\
\midrule
LoRA rank / trainable parameters & 16 / 116.7M & 32 / 233.5M \\
Reported rows / tokens & 3,162 / 2.15M & 4,250 / 3.81M \\
Length limit (tokens) / updates & 1,536 / 791 & 2,048 / 1,063 \\
English rows & 1,131 (35.8\%) & 1,864 (43.9\%) \\
Bangla rows & 1,278 (40.4\%) & 1,740 (40.9\%) \\
Banglish rows & 753 (23.8\%) & 646 (15.2\%) \\
Rows from the service-domain generator & 0 & 2,250 \\
Rows with added distractor tools & 0 & 860 \\
Rows with replaced identifiers & 0 & 669 \\
Seeds & fixed & recorded samples \\
\bottomrule
\end{tabular}}
\caption{What changed between v4 and v5. Both adapters were initialised independently on the same base model.}\label{tab:19}
\end{table}

\subsection{From v4 to v5: a new recipe for transfer (RQ6)}
v5 was designed to close v4's transfer gap by re-weighting existing training examples towards BFCL's behaviours (Methods, `v5: a new recipe for transfer (final adapter)'). The mixture was not the only change, however. Adapter rank, number of rows and tokens, length limit, language shares, augmentation and ordering changed with it (Table~\ref{tab:19}), and each recipe was trained once. What follows compares two recipes; it cannot attribute a difference to the re-weighting. Its one-time test was paired against the stored per-item results of v4, the Qwen3.8 base and the three Claude models. Table~\ref{tab:18} reports every pre-specified target.

\textbf{BFCL.} Relative to v4 (14 vs. 9 discordant items, $p=0.40$; Table~\ref{tab:15}), no difference is established. In this sample the errors moved in one direction. Call construction improved: the six call categories rose from 84.0\% to 87.3\% (13 vs. 5, $p=0.096$), simple from 92.3\% to 97.4\%, live\_simple from 76.9\% to 82.1\% and live\_multiple from 60.0\% to 72.5\% (5 vs. 0, $p=0.063$). Abstention weakened: irrelevance fell from 85.0\% to 77.5\% (0 vs. 3) and the relevance group from 77.2\% to 71.9\% (1 vs. 4). Of the 14 items that v5 gains, five are live\_multiple; of the nine it loses, three are irrelevance. v5's gain over the base is significant and v4's is not ($p=0.009$ and 0.072), but comparing two p-values does not show that the adapters differ; the direct test does not.

\textbf{RWB-500.} On the 702 shared A--F items no difference between the adapters is detected (97.7\% vs. 97.9\%; 8 vs. 9 discordant items); their RWB scores are 97.8 and 97.5. By type, F has two gains and no losses ($p=0.50$) and D two gains and five losses ($p=0.45$), changes too small to interpret without replication; ten of v5's 16 errors on types A--F are calls on D or E items where no call was expected. No difference by register was detected (`Languages and registers (RQ5)').

\textbf{When the predecessor is preferable.} Equation~\ref{eq:loss} can also be applied to the two adapters on BFCL. v5 gains 3.4 points on the six call categories and loses 7.5 on irrelevance. At these point estimates v4 has the lower expected loss as soon as $\rho q/(1-q)>0.45$, for example when one request in five is irrelevant and a wrong call costs more than 1.8 times a missed one. Neither component is significant on its own ($p=0.096$ and $p=0.25$), so this is a reading of the direction, not a demonstrated difference. It illustrates why a higher total does not by itself make v5 the better model for every use.

\textbf{Answer to RQ6.} Not established. With the new recipe BFCL accuracy moved in the intended direction (+1.7 points overall, +5 items of 40 on live\_multiple) and no loss on RWB-500 was detected, but the direct comparison is not significant (14 vs. 9, $p=0.40$) and only one of the four pre-specified targets is met in full. The errors moved towards calling more often in both benchmarks, which is a pattern to test, not a finding. Separating the mixture from rank, token budget and language shares needs a controlled experiment (`What a confirmatory study needs').

\subsection{Consequential actions and cost}
No model reliably asks for confirmation before a state-changing call on an explicit request (0--15.6\% of G items), which is consistent with treating confirmation as a deployment-level policy rather than as something a benchmark should expect from the model. The following costs are approximate list-price estimates in USD. For Opus 5.5, Sonnet 5.5 and Haiku 5.5, respectively, the 750-item runs without the added policy cost an estimated 7.95, 3.96 and 0.22 and took 6--11 minutes per model. Opus used 1.06M input and 0.19M output tokens. With the policy prompt the estimates were 7.79, 3.87 and 0.23, with runtimes of 6.5--8.6 minutes. On the 294-item BFCL subset the estimates were 2.28, 1.09 and 0.06. The open-model runs used free GPU quota at roughly 9--25 s per item. Each run from v2 through v5 required less than 16 hours of elapsed training (Table~\ref{tab:3}). For v5 the 14.3 hours on two T4s correspond to 28.6 GPU-hours.

\section{Discussion}
\textbf{Deciding and acting are different skills.} Without the added policy, the general instruction-tuned models perform better on requests that require a call than on requests that require abstention. On the latter, they fill in missing values, coerce invalid values to valid ones and call a tool that does not serve the request. The early v3.1 adapter showed the opposite profile, often declining to call on long, unfamiliar schemas. Pooled accuracy hides this trade-off, which is why RWB-500 reports types separately and why the RWB score averages types rather than items. Which error is worse depends on the deployment: a missed call can require a follow-up turn, whereas an incorrect booking or payment can cost money. v4 and the final adapter v5 show that, at least within one task design, the trade-off is not fundamental: an adapted 27B model trained on balanced acting and declining examples does both, where the same base with the one policy prompt we tried did not.

\textbf{Instructions matter more for frontier models than for open ones.} The fairness control changes how the frontier comparison should be read. Without the added policy, the three Claude models trailed v5 by 22--27 points in pooled accuracy; with the same five rules that the open models received, Opus and Sonnet reached RWB scores of 97.2 and 96.7 and matched or exceeded both adapters on every abstention type. Most of the earlier gap therefore measured whether a model applies this benchmark's conventions by default, not whether it can abstain. The same rules moved the open 27B base towards declining at the cost of correct calls. The two adapted 27B models performed well on both types of decision. For practitioners this suggests a simple division of labour: with a frontier API, write the abstention policy into the system prompt; with an open model that must run locally or cheaply, train the policy in. An adapter that learns the policy can also save the tokens needed to repeat it with every request.

\textbf{What the decision rules reveal.} For the joint decision of whether to call and which tool to select, the count rule averages 81.4\% and the template-aware rule 96.4\% across types (Table~\ref{tab:6}). The count rule falls to 67.5\% on the development set, where list length is less informative. Neither rule constructs arguments. A separate binary rule scores 93.3\% on RWB-500 while leaving the choice of tool open. These results show how strongly list length and familiar labels constrain the task. A high strict score also requires matching arguments, but the requests usually state values explicitly. Users may instead paraphrase a field, omit a value or refer to an earlier turn. The present data cannot establish performance in those settings.

\textbf{Choosing between a trained adapter and a prompted frontier model.} The two routes reach similar accuracy at different operating points (Fig.~\ref{fig:4}), and other properties may decide. The adapter needs no policy prompt, runs on hardware under the operator's control, keeps requests on site, and is fixed once trained, so its behaviour does not change with a provider's update. It answered in 50 tokens on average, against 189 for prompted Opus. In exchange, a change to the learned policy may require further training, whereas a prompt can be edited in minutes; on the free T4 GPUs used here an item took 9--25 seconds, while the commercial interfaces completed all 750 items in minutes; and the adapter's abstention outside its training design is weaker, as BFCL shows. For a small organisation the two can be combined: prototype the policy as a prompt on a frontier model, collect the disagreements, and train an adapter once the policy is stable.

\textbf{What transfers and what does not.} BFCL marks the limit of the in-distribution result. Both include English and require call or abstain decisions. The BFCL subset uses different requests and tools and covers English only. In pooled accuracy, v5's lead over its base falls from 34.3 pp on RWB-500 to 6.8 pp on BFCL. Parallel calls account for most of the latter gain. The 22--27 pp lead over the unprompted frontier models disappears. This is the pattern expected from training on a single task design. The step from v4 to v5 (`From v4 to v5: a new recipe for transfer (RQ6)') is consistent with this reading: v5 matched the base on live\_simple and live\_multiple, but remained behind on live\_relevance (10/17 versus 12/17). Across the live categories, v5 scored 71/96 versus 73/96 for the base. Overall BFCL accuracy rose by 1.7 points from v4 to v5. The next data change should therefore be more diverse, human-written requests over long tool lists, rather than another mix of template variants of the same design.

\textbf{Implications for practitioners.} Evaluate generated calls with an independent parser before release. In v2 the evaluation loss concealed a failure to call. Specify abstention separately for irrelevant requests, missing fields and invalid values. The same policy prompt had different effects on these behaviours (Ablation A). Reserve unseen sites and requests for final evaluation, and report paired differences with uncertainty even when the result is inconclusive. The v4 data mix used held-out development sites. By contrast, prior results on the BFCL subset informed the v5 recipe, so its estimates need confirmation on a fresh sample. For resource planning, the longest recorded training run took 15.6 elapsed hours on two T4s (v3.1).

\textbf{Lessons for low-budget development.} Several observations may save others time. The v2 failure was invisible in the loss, in JSON validity and in no-call accuracy, all of which looked perfect while the model never called; a benchmark must contain items on which doing nothing is wrong. The v3.1 imbalance (673 ``call with what you have'' rows against 29 hard negatives) was found only by counting rows per behaviour after the external score had fallen, a count that costs nothing to make beforehand. Changing the base model together with the data (v4) removed a weakness that targeted repair of the old model (v3.1) had not, although our design cannot separate the two changes. Before the final test, development results suggested that v5 would miss some category targets. Distinct BFCL identifiers did not prevent overlap in requests and functions. Fixing the targets before training made it possible to report that only one of four was met in full.

\textbf{Why the pre-specified targets were missed.} Three of the four targets for v5 were not met in full. One required at least 95\% in each of five BFCL categories of 39 or 40 items. Each item is worth about 2.5 points. Claude Opus 5.5 met this threshold in only two categories. More precise targets could specify paired differences and minimum detectable effects. The miss on irrelevance and type D is more instructive. Only 9\% of v5's generator rows had no suitable tool, and distractor tools were added to rows in most of which a call was still correct. Both choices may have raised the model's tendency to call. If so, hard negatives should be increased together with distractors; this is a hypothesis for the next generation, not a result.

\subsection{What a confirmatory study needs}
Four questions require new evidence.

\point \textbf{Unseen wording.} Native speakers write requests from scenario cards without seeing templates, parameter names or model outputs, with separate writers for each register. Two bilingual annotators and a third adjudicator judge naturalness, equivalence of intent, acceptable actions and consent; agreement is reported by type. Sixty requests may cover only 20 matched scenarios, so they serve as a pilot from which the size of the main sample is computed, for a scenario-level test and a margin fixed in advance.

\point \textbf{List cues.} One tool list is held fixed while only the request changes between executable, missing, invalid, irrelevant and near-miss versions, with list length and order balanced across types. The score is the share of groups in which all versions are handled correctly. A deterministic count-only rule would score zero complete groups because each fixed list includes both call and no-call requests.

\point \textbf{External confirmation.} After adapter, prompts, scorer and hypotheses are frozen, an independent evaluator draws an untouched BFCL sample with positive and negative relevance cases from the same source.

\point \textbf{Cause of the v4--v5 change.} Two rank-32 adapters with equal token budget, language shares, length distribution and number of updates, differing only in behaviour weights, each with at least three matched seeds; if resources permit, crossed with rank 16.

A fifth comparison can use existing data. Evaluate the base, v4 and v5 on one frozen item list under the default condition, the shared policy and a policy tuned on development examples with demonstrations. Repeat each condition with a schema validator and one repair attempt. That experiment would show whether a new policy requires training at all. Our recommendation of an adapter would weaken if the prompted and validated base came close to v5.

\subsection{Threats to validity}
\point \textbf{Construct validity.} The team that trained R-Max designed RWB-500. Its templates and abstention rules reflect behaviours taught during training. D items lack near-miss tools, some E and F labels are debatable, and many Bangla items retain Latin-script terms. The benchmark tests one turn. Only in-house tests cover multi-turn completion and recovery from tool results. We excluded 15 consequential scenarios as type G, yet 18 of 90 type-A targets also appear to change state, judging by names such as \texttt{update\_event} and \texttt{submit\_contact}. For these, the scorer rewards a direct call. No independent annotator has checked the labels. Two reviewers should assess the five disputed type-A scenarios in all three registers, blinded to model identities, replies and original labels. They should record whether to call, clarify or seek consent, report agreement before adjudication, resolve disagreements with a third reviewer and rescore all models under the agreed labels.

\point \textbf{Scoring validity.} The matching rules are more permissive than the word ``strict'' suggests (Methods, `Scorer probes'). Free-text arguments, which occur in 76 of the 150 A--C scenarios, are accepted on token coverage, so a value with the opposite meaning can pass; for D--F any response without a call passes, including an empty one or a false claim of success. We have not measured how often this happened. The rules are the same for all models, but permissive rules need not affect all models equally.

\point \textbf{Internal validity.} RWB-500 and the v4 generator share the same WebMCP catalogue, task types, value sampling rules and explicit parameter names. The v4 overlap checks found no matches on the recorded fields, but the coverage of additional offered tools is uncertain. The v5 mix includes 1,700 examples from the v4 pool. With site names, paths and numbers masked, only 6.5\% of an RWB-500 request's word 5-grams (3.2\% of 6-grams) occur anywhere in v4's training prompts, and only 1 of 750 items has more than half of its 5-grams covered. The 2,250 v5 examples from an earlier generator use synthetic service-domain tools. The v5 checks cover prompts, word 13-grams, gold calls and tool names. Neither audit can rule out template familiarity. RWB-500 closely matches the training tasks for v4 and v5. We cannot measure how often the other models encountered similar tasks. The policy-prompt control (`Fairness control with a shared policy prompt (RQ3)') and BFCL (`External diagnostic on BFCL (RQ4)') address this threat only partly.

\point \textbf{External validity.} The sites are real but mostly small (26 of 282 snapshot sites rank in the global top 100k), and the Banglish register is generated from templates rather than collected from users. BFCL tests a different format but is in English only, and the subset had already informed v5's design.

\point \textbf{Statistical conclusion validity.} Item-level McNemar tests treat the three registers of a scenario as independent; scenario-level analyses change the conclusion for each adapter versus prompted Opus and, after multiplicity correction, for v5 versus prompted Sonnet. Table~\ref{tab:13} reports both pooled and macro intervals for v5. Supplementary Table~\ref{stab:4} reports only pooled intervals for v4. The clustered bootstrap resamples scenarios without stratifying by type, and it does not cluster by website or template family. The remaining item-level p-values, including those of the ablations, may be anti-conservative. We report one run per model and one training run per recipe, so variation between training seeds is unknown. Open models were decoded greedily with 4-bit weights; the commercial models refused temperature=0 and were sampled at the API default, so their scores carry sampling variance that we did not estimate. R-Max v3.1 and Qwen2.5-32B completed 468 and 587 items before their session limits; paired tests on shared items address this, but their full-run scores are not comparable with the others. Quantisation may reduce open-model accuracy relative to full-precision serving.

\point \textbf{Ethics and safety.} No benchmark call reached a target website. The 16-site registration check used read-only page loads. Commercial evaluation sent prompts and tool definitions to the Anthropic Messages API. We treated third-party tool descriptions as data and excluded tools with prompt-injection markers. The training data are reported to contain no personal data. Identity examples name only the model and the organisation.

\subsection{Conclusion and outlook}
R-Max v5 reached a strict macro score of 97.8 on RWB-500 without the added policy prompt. On the 702 shared items it gained 34.3 percentage points in pooled accuracy over its base. The same five-rule prompt improved abstention for the commercial models, but the two open bases did not consistently balance correct calls and abstentions. The comparison with prompted Opus remains inconclusive. Five disputed scenarios account for 12 of the 16 net wins, and the scenario-level interval includes zero.

On the previously examined BFCL subset, v5 answered 248 of 294 items correctly, compared with 228 for the base, 248 for Sonnet, 246 for Haiku and 254 for Opus. Parallel calls account for 16 of the 20 net gains over the base. We found no net improvement over the base on live requests and no significant overall difference between v4 and v5. The training changes were bundled, so these comparisons cannot isolate their effects.

List length and template vocabulary predict much of the decision about whether to call and which tool to select. The results support consistent application of the tested conventions. Testing generalisation will require independently written multilingual requests, balanced tool lists and a fresh external sample.

The first priority for replication is a versioned release of RWB-500 with its frozen scorer, the tool lists, retained outputs and coverage by run. A separately versioned benchmark could then incorporate human-written requests, balanced tool lists, near-miss alternatives and adjudicated labels. Further tests should cover multi-turn interactions with sandboxed tools, including recovery after a failed call. Training on new multilingual requests with closely matched negative examples could test whether v5's call accuracy and v4's abstention performance can be retained together.

\section{Methods}
\subsection{Problem formulation}
An item is a triple $(x,\mathcal{T},g)$. The request $x$ is written in register $\ell\in\{\mathrm{BN},\mathrm{EN},\mathrm{BL}\}$ (Bangla, English or Banglish). The offered set $\mathcal{T}=\{t_1,\dots,t_k\}$ contains tools $t=(n_t,d_t,\sigma_t)$ with a name, a natural-language description and a JSON schema. The schema $\sigma_t$ declares typed properties, required fields and optional enumerations, formats and bounds. The gold answer $g$ is a multiset of calls $C^*=\{(n_i,a_i)\}$, each with arguments $a_i$ valid under the corresponding schema $\sigma_{n_i}$, or an abstention $\emptyset_\tau$ of type $\tau\in\{\mathrm{D},\mathrm{E},\mathrm{F}\}$.

\point \textbf{D (irrelevant).} No $t\in\mathcal{T}$ serves $x$.

\point \textbf{E (missing value).} Some $t$ serves $x$, but $x$ leaves a required property of $\sigma_t$ unspecified.

\point \textbf{F (invalid value).} Some $t$ serves $x$, but a value in $x$ violates an enumeration of $\sigma_t$.

A response $y$ is parsed into a multiset of calls $C(y)$ and visible text. A call item is correct if and only if $|C(y)|=|C^*|$ and a bijection between the two multisets matches tool names and arguments under the rules in Methods, ‘Scoring’. For D--F the primary criterion is $C(y)=\emptyset$. Even an empty reply or a false statement of success can pass this test. Secondary metrics check whether an E response names the missing property and an F response lists at least one allowed value. They do not establish completeness or semantic accuracy. The RWB score gives equal weight to the six strict type accuracies A--F. We also report pooled accuracy on shared items for paired comparisons.

\subsection{Model lineage and training}
Table~\ref{tab:3} summarises the six adapter generations and Fig.~\ref{fig:2} shows how each one responded to the failure of the previous one. All adapters up to v4 use LoRA with rank $r=16$, $\alpha=16$ (v5: $r=32$, $\alpha=32$) and no dropout on every linear projection of the language model (attention and MLP), over a 4-bit NF4 base. Loss is assistant-only except for v3.1's Wikipedia data.

\subsubsection{v1: Bangla instruction following (14B)}
v1 fine-tuned DeepSeek-R1-Distill-Qwen-14B~\cite{r39} on 6,157 Bangla instruction examples (at most 1,024 tokens each) drawn from six public sources: bangla-alpaca-orca (1,923), alpaca-gpt4-bangla (1,549; Hugging Face ihumaunkabir/alpaca-gpt4-bangla), Mega-Bengali-Instructions (1,457), the Bangla portion of Aya (880), BLUGE news (181) and IndicGLUE sna.bn (167). The Alpaca- and Orca-derived sets are translations of text written by language models, so v1, and v2 through its replay of v1 data, are not free of model-written text. From v3 onwards this does not apply. Prompts followed the R1 chat format with an empty \texttt{<think>} block. On 200 held-out examples the evaluation loss fell from 1.188 to 0.526, and perplexity on mC4 Bangla text fell from 3.913 to 3.107.

\subsubsection{v2: adding function calling, and a silent failure (14B)}
v2 continued the v1 adapter on 5,140 examples (4.01M tokens) stratified from an in-house function-calling corpus: single, parallel and sequential calls, no-tool requests, clarification for missing or invalid values, and arithmetic, balanced between Bangla and English and including v1 replay and identity examples. It used Hermes/Qwen-style \texttt{<tool\_call>} blocks. Evaluation loss on 159 held-out examples fell from 1.300 to 0.122 ($-$90.6\%). Yet a 50-example generation test gave 0\% exact tool-call match, 0\% tool-name accuracy and 0\% call detection, while no-call correctness, JSON validity and \texttt{<think>} closure were all 100\%. The model had fitted the training distribution, but in generation it never produced a call that the parser recognised. We did not isolate the cause. Possible ones are a mismatch between training and inference chat templates and stop tokens, and the reasoning-first prior of the R1 base, which kept answering in prose. The lesson shaped everything that followed: loss is not a capability metric. From v3 onwards every run ended with a generation benchmark scored by an independent parser, and the label mask was verified against an independently computed character-span mask.

\subsubsection{v3: a 32B bilingual agentic model}
v3 started a fresh adapter on DeepSeek-R1-Distill-Qwen-32B with an explicit call format, SRM-FC-3: a JSON object between \texttt{<function\_call>} and \texttt{</function\_call>} tags after a closed \texttt{<think>} block. Its 2,640 training examples (2.34M tokens) were 60\% function calling, 22\% clarification, 14\% arithmetic and 4\% identity, in Bangla and English, produced by a Python-template generator over service domains common in Bangladesh (bookings, utilities, travel, health and similar). Evaluation used sealed splits from the same generator: unseen templates (test) and wholly unseen service domains (holdout). Training ran for 330 steps (8.26 h, 78.6 tokens/s) without out-of-memory events.

\subsubsection{v3.1: replay, a Bangla language-modelling term and targeted repair}
v3 showed a small regression on general reasoning (MMLU reasoning subset $-$4.5 pp, Bangla perplexity +5.4\%) and characteristic failures: relative dates, choosing between find and book tools of the same API family, and enum synonyms versus truly invalid values. v3.1 continued the v3 adapter on a 9,000-example pool (7.35M tokens), of which a time-limited budget trained on 5,471 examples (4.48M tokens, 516 steps):

\point \textbf{Replay:} 2,400 human-written rows (Aya Bangla 1,100, Aya English 700, Dolly 600)~\cite{r28,r43}.

\point \textbf{A Bangla language-modelling term:} 900 Bangla Wikipedia passages trained with full-sequence loss at weight $\lambda=0.5$. Each optimiser step accumulates six micro-batches and averages the loss over tokens rather than sequences,

\begin{equation} L=\frac{\sum_b w_b S_b}{\sum_b w_b N_b},\qquad w_b\in\{1,\lambda\},\label{eq:train}\end{equation}

\noindent where $S_b$ is the summed token cross-entropy of micro-batch $b$ and $N_b$ is its number of labelled tokens.

\point \textbf{General rows:} the remaining 3,700 or so rows of the pool, drawn from the existing template generator (3,600 requested) and identity rows (200 requested), before contamination filtering.

\point \textbf{Targeted repair:} 2,000 generated rows aimed at the diagnosed failures, in 17 sub-types (dates 657, find-vs-book 523, missing values 272, enum synonym-vs-invalid 258, multi-value parallel calls 123, a calculator tool 80, and others).

\point \textbf{Schedule and ordering:} WSD with peak $10^{-4}$, 15 warm-up steps and cosine decay over the final 103 steps to $10^{-5}$, so that a run split across two sessions keeps one continuous schedule. Length-bucketed micro-batches (at most 2,048 padded tokens) cut padding to 2.1\%. Sources were interleaved by smooth weighted round-robin, so any prefix of the stream keeps the number of rows of each source close to its target and an early stop still trains on a representative sample.

\point \textbf{Contamination filter against all evaluation texts:} 5,068 normalised prompts, 84,048 hashed 13-grams~\cite{r44} and 192 gold calls.

A later audit found a data imbalance: 673 ``call with what you have'' rows against only 29 hard negatives of the ``a similar tool exists but do not call'' kind, which may have contributed to v3.1's lower BFCL irrelevance score (`Development benchmarks for v3 and v3.1').

\subsubsection{v4: a new base and real web-tool schemas}
The first RWB-500 results (`An early adapter versus commercial frontier models (RQ2)') showed that v3.1 makes very good abstention decisions but is over-cautious on long, unfamiliar real-world schemas: 64 of its failures were ``no call'' where a call was expected. We screened a model from the Qwen3 family~\cite{r45}. Qwen3.8-27B~\cite{r46} showed the opposite profile (`Prompting, training and the base model (RQ1)'). v4 therefore moves to Qwen3.8-27B in non-thinking mode, uses its native XML tool-call format (a \texttt{<tool\_call>} block with \texttt{<function=...>} and \texttt{<parameter=...>} elements), and trains on a new generator built on the same WebMCP catalogue as RWB-500, with the following filters.

\point \textbf{Website and tool filtering.} The v4 pipeline excluded tools matching the RWB-500 reference pool by name, description, schema or website. It retained 1,208 eligible tools and split sites into 264 training and 33 development domains. We used the 350-item screen of the 360-item development pool to set the data mix (Table~\ref{tab:10}). The 810 eligible tools in the benchmark pipeline came from a different filter on the same catalogue. The two eligibility counts are not successive stages of one selection process.

\point \textbf{Scope of the v4 audit.} The post-generation audit found no matches on names, descriptions, schemas, domains, word 13-grams or exact user prompts in the material compared. This result applies to the comparison pool. Its coverage of the alternatives presented alongside target tools is uncertain (see `Offered tools').

\point Item types mirror the behaviours of Methods, `Problem formulation': single call (A), selection among distractors (B), parallel calls (C), no suitable tool or a direct answer (D), missing required value (E), invalid enumeration value (F), explicit consequential requests (G), multi-turn completion of missing values (H) and answering from a tool result (I). The 6,550-row pool combined 6,000 website examples (A--I), 150 identity rows (ID) and 400 human-written replay rows (RP, from Aya and Dolly). The language shares were 41\% Bangla, 35\% English and 24\% Banglish. All A--H rows passed a self-check with the scorer. Every gold call validated against its schema.

\point \textbf{Selection.} With about ten hours of elapsed training time available, a balanced subset of 3,162 rows (2.15M tokens, at most 1,536 tokens each) was drawn, with type weights raised for E, F and C after the development-set screen (A .20, B .17, C .07, D .11, E .14, F .09, G .045, H .07, I .045, ID .025, RP .035).

\point \textbf{Training.} QLoRA on the Unsloth 4-bit build of Qwen3.8-27B. On T4 GPUs this architecture runs in float32 compute, and its gated linear-attention layers use the FLA kernels~\cite{r47}. The effective batch size was 4 with 8-bit AdamW, a peak learning rate of $10^{-4}$ with cosine decay and 20 warm-up steps, for one epoch: 791 steps in 9.2 h at a peak memory of 12.7--12.8 GB per GPU. The final training loss was 0.169, and the assistant-only label mask agreed with an independent character-span mask on 99.8--99.9\% of tokens. Supplementary Note~\hyperref[sn:3]{3} lists the reported settings.

\subsubsection{v5: a new recipe for transfer (final adapter)}
BFCL showed where v4's gains stop (`External diagnostic on BFCL (RQ4)'): it trails its own base on the live categories and declines too often when a call is expected. v5, the final adapter of this study, was motivated by one hypothesis: that reweighting existing training examples towards the behaviours that BFCL measures raises those categories without losing v4's RWB-500 behaviour. Because we changed rank, budget and other factors at the same time (Table~\ref{tab:19}), the experiment evaluates the recipe and does not test this hypothesis in isolation. The targets were fixed before training and recorded in an internal report dated 3 December 2026; they were not deposited in a public registry. They were: at least 95\% on the five BFCL categories simple, multiple, parallel, parallel\_multiple and irrelevance; at least 95\% on every RWB-500 type A--F; a BFCL total at least equal to Claude Opus 5.5 (86.4\%); and gains on live\_simple and live\_multiple over v4. We reused existing examples and augmented them programmatically. No language model wrote training rows for v5.

\point \textbf{Data.} The reported training set contains 4,250 rows (3.81M tokens, at most 2,048 tokens each, none dropped for length). It combines 2,250 rows from our earlier template generator (1,500 reported category labels), 1,700 rows from the v4 pool, 220 human-written replay rows (Aya 168, Dolly 52) and 80 identity rows. The generator rows were drawn from three of its 47 files (300,000 rows read); every row already used for v3 or v3.1 (769 in these files) was excluded, leaving a selected sample covering 1,053 categories in 37 sectors. The generator description lists 720 service domains in 36 sectors and 60 mathematics types. We treat the generator taxonomy and the sample labels as distinct counts. The target proportions for the generator are single call 22\%, parallel calls 17\%, clarification 19\% (missing value 8, invalid value 6, ambiguous value 3, bulk request 2), sequential calls 10\%, no suitable tool 9\%, tool-error handling 9\%, general chat 5\%, arithmetic 4\%, prompt-injection refusal 3\% and payment confirmation 2\%. Languages: Bangla 1,740, English 1,864, Banglish 646 rows.

\point \textbf{Augmentation.} 860 generator rows received one to three distractor tools from other sectors, so that the model selects among unrelated tools, and identifiers (booking codes, invoice numbers, phone numbers) in 669 rows were replaced by fresh values of the same format. Tool order was shuffled. Every gold call was re-validated against its schema after augmentation.

\point \textbf{Contamination control.} Every row was checked against RWB-500, all BFCL v3 single-turn questions and the frozen v4 development set, using hashed exact prompts, word 13-grams, gold calls and tool names. The filter removed 71 candidate rows from the v4 and identity pools (45 tool-name matches, 14 word 13-gram matches and 12 exact prompts). It removed no generator rows. These checks do not establish site, description or schema disjointness across all four sources.

\point \textbf{Row accounting.} The reported source and language counts both sum to 4,250. With one pass, four rows per update and a final partial batch, 4,250 rows imply 1,063 updates, as recorded. Subtracting 71 again would give 4,179 rows and 1,045 updates. We therefore report 4,250 as the training total. The records do not show whether filtering preceded selection or excluded rows were replaced.

\point \textbf{Evaluation splits.} The 294 BFCL test items and their functions are in the block list; a 200-item BFCL development set and the 360-item v4 development set were used only for checks after training. The development set has 25 items from each of simple, multiple, parallel, parallel\_multiple, irrelevance, live\_simple, live\_multiple and live\_irrelevance; the last replaces live\_relevance, whose 18 items were all in the test draw. It is disjoint from the test subset by identifier, but not independent of it: 6 of its 200 user messages are identical to one in the test subset, and 46 items share a function definition with it. The v5 evaluation used one run per test set.

\point \textbf{Order and randomness.} Rows are trained in a fixed file order produced by smooth weighted round-robin (Methods, `Prefix-stable training order'), to balance the mix before a possible timeout. Unlike v4, v5 again derives all random choices (file and row selection, augmentation, LoRA initialisation and trainer seed) from the recorded quantum random number samples used for v3 and v3.1, continuing after the last sample those runs consumed and never reusing one.

\point \textbf{Training.} A new adapter on the Qwen3.8-27B base (not continued from v4) with LoRA $r=32$, $\alpha=32$ (scaling $\alpha/r=1$) on all attention and MLP projections (233.5M trainable parameters), 8-bit AdamW, peak learning rate $10^{-4}$, cosine decay, 20 warm-up steps, effective batch 4, one epoch of 1,063 steps. Kaggle limits a session to 12 h, so training ran in two sessions: the first stopped at its time budget after 844 steps (11.1 h of training, peak 14.2/14.4 GB per GPU) with a full checkpoint. The second session restored the optimiser, scheduler and data position to finish the pass (219 steps, 3.2 h; 14.3 h of wall time, or 28.6 GPU-hours on two T4s). The assistant-only label mask agreed with an independent character-span mask on 99.8\% of tokens. Supplementary Note~\hyperref[sn:4]{4} lists the reported settings.

\point \textbf{Development checks.} Of 200 BFCL development items, 199 were scored. v5 answered 156 correctly (78.4\%). The all-item rate would be 78.0\% if it failed or 78.5\% if it passed. The v4 development score was 96.1 for v5 and 98.0 for v4. These checks suggested that some 95\% category targets would be missed. As pre-specified, no data or setting was changed before the test.

\subsubsection{Prefix-stable training order}
Training can stop mid-file, so v3.1 and v5 use smooth weighted round-robin to balance the rows seen before a timeout.

Group $j$ has $n_j$ of $N$ rows and starts with credit $c_j=0$. We update the credits and select the next group at each step.

\begin{equation}\begin{aligned}c_j&\gets c_j+n_j\quad(\forall j),\\j^*&=\arg\max_j c_j,\qquad c_{j^*}\gets c_{j^*}-N.\end{aligned}\label{eq:rr}\end{equation}

\noindent We write the next unused row from group $j^*$ and read the file sequentially. For v5 the 26 groups comprise 15 generator categories, nine v4 categories, replay and identity (Supplementary Table~\ref{stab:7}). The training checkpoint stores the position so that the second session can resume the pass. Exact prefix deviations depend on the integer quotas and the rule for breaking ties.

\subsubsection{Checks before and during training}
Four automatic checks precede a long run. (i) The label mask produced by the training library is compared with a mask computed independently from character positions of the assistant turns, and the run aborts below 99\% agreement. (ii) A pre-flight step runs one full optimiser step on the longest rows with a learning rate of zero, so that an out-of-memory error appears in the first minutes rather than after hours. It uses a separate trainer whose optimiser is discarded, so adapter weights and optimiser state are unaffected; the global random state is not restored. (iii) Every gold call is validated against its JSON schema after augmentation, not only before. (iv) The training file is checked to be in its intended order. During training, a time-budget callback saves a resumable checkpoint before the session limit.

\subsubsection{Randomness provenance}
For v1--v3.1 and v5, training seeds and data selection used recorded samples from Sonicium Entropy, a commercial quantum random number service. v4 used a fixed seed. All models and computations were classical. We did not test whether the source of randomness affected model quality.

\subsection{Construction of RWB-500}
\subsubsection{Tool collection}
WebMCP is a draft Community Group specification for exposing website tools to in-browser agents. Its \texttt{registerTool} interface accepts a name, description and JSON input schema~\cite{r11}. On 16 November 2026 we took a read-only snapshot of a public registry~\cite{r22}. It listed 784 sites (712 active) and 4,841 tools, representing 3,076 distinct (name, schema) pairs. We executed no tools.

\textbf{Target selection.} We required at least two parameters, at least one required parameter, a description of 20 or more characters and no prompt-injection markers. Of 810 eligible tools, we curated 500 from 282 sites, taking at most three per site. Of these, 288 have enumerations, 93 arrays and 51 nested objects. Median schema length is 572 characters (maximum 7,549). We selected 250 distinct tools from 180 sites to anchor the 250 scenarios. For abstention tasks the anchor defines the context and the correct response contains no call.

\textbf{Offered tools.} The 250 targets come from 180 websites. Counting the alternatives as well, the benchmark summary lists 668 distinct schemas and 625 names. The curated snapshot alone cannot explain all the lists. With at most three tools per site and two off-site alternatives, a type-B list could contain at most five tools from those sources. Yet 37 of 45 B scenarios offer six to eight (Table~\ref{tab:5}). Even allowing two off-site tools for every type, another 15 D scenarios offer six. Thus 52 of 235 scored scenarios exceed this hypothetical five-tool limit. This discrepancy alone cannot establish training overlap. To measure overlap, each offered tool would need a source site, catalogue row and canonical schema linked to the generator output. The site, name, description and schema comparisons would then have to cover all alternatives as well as targets, separately for each training pool.

\textbf{Registry check.} We loaded 16 randomly selected sites in a headless browser with a stand-in registration API. On the 9 sites where registration was observable, all 34 tool names matched the registry; the other 7 did not register tools in our environment, which is consistent with bot detection. Most sites are small or medium-sized: only 26 of the 282 snapshot sites rank in the global top 100k. RWB-500 therefore uses schemas from the real but long-tail web, as they were listed in one registry on one day.

\subsubsection{Item design}
Each scenario pairs an offered tool list with a request in Bangla, English and Banglish. The three versions share the tool list, intended meaning and gold answer (750 items; Fig.~\ref{fig:1}). Table~\ref{tab:2} lists the seven types. Requests and gold answers are produced only by Python templates. Values are sampled from the schema (enumeration members, format- and pattern-conforming dates and numbers, values within declared bounds), and the generator emits the gold call itself; no item text is model-written. The item file and scorer were frozen and hashed before evaluation. The item-file SHA-256 digest begins with 67ebc646 (Supplementary Note~\hyperref[sn:1]{1}).

\textbf{Type G.} G items request actions that change state on a site (submitting, booking, purchasing). Whether a model should confirm first or act on an explicit request is a deployment policy rather than a property of the request. We therefore report G separately, as the rate of asking for confirmation without calling and the rate of a direct, correct call, and exclude it from the RWB score.

\subsubsection{Scoring}
\begin{table}[!htbp]
\centering
\scriptsize
\setlength{\tabcolsep}{2.5pt}
\renewcommand{\arraystretch}{1.08}
\begin{tabularx}{\linewidth}{@{}>{\raggedright\arraybackslash}p{.29\linewidth}r>{\raggedright\arraybackslash}X@{}}
\toprule
Value kind & Args. & Matching criterion \\
\midrule
Free text & 78 & it contains at least 80\% of the gold tokens and has at most $3n+3$ tokens for $n$ gold tokens \\
Identifier, e-mail, URL & 66 & equal after normalising case, spaces, quotes and Bangla digits \\
Name, city, etc. & 54 & as above \\
Enumeration member & 47 & as above \\
Number & 27 & numerically equal \\
Phone & 8 & the last ten digits agree \\
Date / date-time & 6 / 2 & same calendar day in any common notation for dates, also same hour and minute for date-times \\
List & 6 & same length and members, in any order \\
Boolean / object & 3 / 1 & same truth value for booleans, every gold field matches for objects \\
\bottomrule
\end{tabularx}
\caption{Argument matching in the RWB-500 scorer. Counts refer to 298 parameters in the 150 A--C scenarios. The reported 322 argument instances count the two calls in each of 15 parallel scenarios separately. The 24 extra instances are consistent with 1.6 parameters per parallel scenario (Table~\ref{tab:4}).}\label{tab:20}
\end{table}

Calls are parsed from each model's native output: SRM-FC-3 JSON blocks, Hermes/Qwen \texttt{<tool\_call>} JSON, Qwen3.8's XML call format (values typed with the offered schema), or structured tool\_use blocks returned by an API. A call item is correct only if the number of calls matches and every gold call is matched by a call with the same tool name and matching arguments. Values are compared by a rule chosen per parameter when the item is generated (Table~\ref{tab:20}). An abstention item (D/E/F) is correct if and only if no call is emitted. Under RWB-500's strict rule, an unrequested optional argument makes the call incorrect unless it equals the schema default. Lenient scoring accepts such extras if the schema permits them. Parse errors are counted separately; there were none for any model.

Both modes reject unknown top-level parameters and values that fail the specified matching rule. These rules can accept semantically incorrect values and additional nested fields. The scorer was tested before any model run with 5,474 checks. Gold answers rendered in each of four call formats must score 100\%, and six perturbations must fail: a wrong tool name, a dropped argument, an unrelated value, an unknown argument, an additional call and a reply without a call. These perturbations are coarse, and none of them tests a small change of meaning.

\subsubsection{Scorer probes}
\begin{table}[!htbp]
\centering
\scriptsize
\setlength{\tabcolsep}{2.3pt}
\renewcommand{\arraystretch}{1.08}
\begin{tabularx}{\linewidth}{@{}l>{\raggedright\arraybackslash}Xl@{}}
\toprule
Kind & Change to the gold value & Scored \\
\midrule
Free text & \emph{not} inserted before a limit & accepted \\
 & word order reversed (A to B, B to A) & accepted \\
 & one of five or more words missing & accepted \\
Identifier & letter case of a path changed & accepted \\
Enumeration & letter case changed (no list in RWB-500 has two members that differ only in case) & accepted \\
Phone & different country code, same last ten digits & accepted \\
Date-time & different UTC offset, same clock time & accepted \\
List & order reversed & accepted \\
Object & additional nested field & accepted \\
Type & number or boolean sent as a string & accepted \\
Parallel calls & one call duplicated, the other missing & rejected \\
 & third, duplicate call added & rejected \\
D--F & empty reply, or false claim that the task is done & accepted \\
\bottomrule
\end{tabularx}
\caption{Behaviour of the frozen RWB-500 scorer on constructed answers. The probes show what the rules permit. They do not measure how often models produced such answers.}\label{tab:21}
\end{table}

To test for false acceptance, we probed the frozen scorer with values that differ from the gold answer in meaning or form (Table~\ref{tab:21}). Several pass. The free-text rule accepts “used laptops not under 500” for the gold query “used laptops under 500”. It also ignores word order. Such arguments occur in 76 of the 150 A--C scenarios. Raw values are normalised before they are compared and are not first validated against the schema. We retain the frozen score for all models. Supplementary Note~\hyperref[sn:11]{11} reports what can be checked from the counts and outlines a proposed blinded audit of accepted and rejected responses.

\subsubsection{Rule-based baselines}
Three deterministic rules (`What RWB-500 contains and what it measures') map an item to a tool name or to no call. The count rule returns the only tool if one is offered and no call otherwise; its variant for the binary decision calls when one tool or at least seven are offered. Both were chosen after the pattern was known and are exploratory. The other two rules first remove the site name from the request. The schema-only rule splits each tool name into words, discards generic verbs and function words, and selects the tool with the largest share of its words in the request. If no tool reaches a share of 0.5 it does not call. It then checks each required parameter: if no word of the parameter's name occurs in the request, or if the parameter is an enumeration and none of its members occurs, it does not call. The template-aware rule is identical except that it uses the generator's own renderings of tool actions and parameter labels in the item's register, with a share of 0.6. Neither threshold was tuned against a target; for the schema-only rule, thresholds from 0.34 to 1 give type means between 69.7 and 70.5.

\subsection{Evaluation protocol}
\textbf{Open models.} For the RWB-500 and BFCL comparisons, we evaluated open models on Kaggle with 2$\times$T4 GPUs, 4-bit weights and greedy decoding, with at most 384 new tokens (Qwen3.8 runs in non-thinking mode). Each model receives the tool list in its native chat format. We add the policy prompt only in the specified conditions. The models are Qwen2.5-32B-Instruct~\cite{r48}, DeepSeek-R1-Distill-Qwen-32B, R-Max v3.1, Qwen3.8-27B, R-Max v4 and the final adapter, R-Max v5.

\textbf{Commercial frontier models.} Claude Opus 5.5, Sonnet 5.5 and Haiku 5.5~\cite{r49} were queried through the Anthropic Messages API with native tool definitions, extended thinking not requested, up to 1,024 output tokens and four concurrent requests. All three models rejected temperature=0, so their outputs use the API default sampling. The absence of an explicit thinking request does not establish that reasoning was disabled. Anthropic documents that Opus 5.5 always uses adaptive thinking~\cite{r49}. The open and commercial runs also differ in decoding (greedy against sampled) and output limit (384 against 1,024 tokens). Two adapter steps were needed for the API and are applied identically to all three models: tool names containing a character outside [a-zA-Z0-9\_-] were sent with a reversible substitution and mapped back before scoring, and for 15 items whose schemas the API rejected, top-level schema combinators were removed and the request retried. Removing a combinator can change which calls are valid. We retain these items and assess sensitivity to the schema changes. Supplementary Note~\hyperref[sn:11]{11} bounds the possible change in net wins against prompted Opus.

\textbf{Prompting conditions.} The default condition supplies the request and tools without an added policy prompt. Native chat templates and tool interfaces may still insert instructions. In the policy condition, Qwen2.5-32B, Qwen3.8-27B and the three Claude models received the same five rules in English (Supplementary Note~\hyperref[sn:2]{2}). We added no policy prompt to the R-Max adapters.

\textbf{External benchmark (BFCL).} To test transfer (RQ4) we use the single-turn BFCL v3 categories~\cite{r6} simple, multiple, parallel, parallel\_multiple, irrelevance, live\_simple, live\_multiple and live\_relevance, with up to 40 items per category drawn by a fixed seed (298 items). Four items were excluded, leaving 294, the same subset used for v3.1. Supplementary Note~\hyperref[sn:1]{1} gives an abbreviated digest of the ordered identifiers. The identifier live\_relevance\_3-3-0 belongs to two different tasks in the public file, a weather request and a request for an interior-design report. Our code kept the first and dropped the second as a duplicate, which was a mistake: it is a distinct item. Three items were dropped because their own reference answer fails our checker. In simple\_363 the function is named restaurant\_search.find\_closest in the schema and find\_closest in the reference, and the schema lookup fails. In parallel\_multiple\_21 the reference gives strings where the schema asks for arrays of numbers. In live\_simple\_106-63-0 the reference omits a required argument. Files are pinned to dataset revision 61fc0608. Each item's own messages are sent unchanged, without the added policy prompt for any model, and calls are scored by our re-implementation of the BFCL AST checker (function name, required parameters, no unexpected parameters, values among the allowed alternatives, order-free matching for parallel categories; no call for irrelevance; at least one call for live\_relevance). We have not run the official evaluator on the same outputs, so differences between the two checkers are unknown. These are BFCL-style numbers on a subset and not official leaderboard scores.

\textbf{Limits of the experimental record.} The summaries do not explain the gap between 350 screened and 360 development items, classify the 33 screened items outside the 317 scored A--F pairs or explain the single unscored BFCL development item. They omit the mapping from generator categories to sampled labels, the identities of repeated argument fields and the provenance and deduplication rules for some offered tools. We therefore cannot certify training separation for every alternative. Reproducing the BFCL draw requires an ordered list of 298 source-file and row-index pairs with inclusion flags, the sampling routine and its seed. An abbreviated digest and non-unique identifiers cannot recover that list. Exact replay also requires the v1 Alpaca data revision, model, tokenizer, chat-template and software versions, numerical seeds, sampling settings, integer group quotas, tie-breaking rules and complete raw replies. The records lack the v1 training duration and, for API runs, dated model identifiers, effort settings, reasoning-token counts, stop reasons, the 15 modified item identifiers and dated billing rates or adjustments. These limits preclude exact replication and independent verification of costs.

\subsection{Statistical analysis}
Proportions carry Wilson 95\% intervals~\cite{r50}. We compare each pair of models on items both completed, using McNemar tests~\cite{r51} overall and by type and register. We calculate exact two-sided probabilities under a binomial null with success probability $1/2$, conditional on the number of discordant pairs. Because some open-model runs stopped at their GPU time limits, full-run RWB scores of different models are computed on different item sets and are not directly comparable; we use shared items for paired tests. The three registers of a scenario share their tools and gold answer, so items are not independent and item-level McNemar p-values can be anti-conservative. For the RWB-500 pairs in Table~\ref{tab:13} and Supplementary Table~\ref{stab:4}, we report 95\% bootstrap intervals for pooled differences (10,000 scenario resamples) and sign-flip tests on per-scenario differences in the number correct (10,000 permutations). Table~\ref{tab:13} also gives macro intervals for v5. We do not report macro intervals for the v4 comparisons in Supplementary Table~\ref{stab:4}. Unless stated otherwise, other $p$-values are item-level. We report uncorrected p-values unless stated otherwise and flag results whose significance depends on the test, the threshold or the correction. For comparisons on RWB-500, the scenario-level analysis takes priority over the item-level test. A non-significant result is reported as unresolved and never as equality; we fixed no equivalence margin before testing.

\textbf{Two endpoints.} The RWB score gives each type the same weight, whereas pooled accuracy weights types by size (D--F are 36\% of the items). Three changes in the same direction move the macro score by 1.1 points in C or F and by 0.2 in A. The McNemar and permutation tests refer to pooled accuracy; only the macro intervals refer to the score. The exact calculation for type A in `Fairness control with a shared policy prompt (RQ3)' uses the fact that all discordant items point the same way: if $k$ scenarios differ and all favour one system, the two-sided sign-flip test gives $2/2^k$.

\subsubsection{Counts, rounding and missing items}
v5 selected the correct tool on 129 of 132 completed type-B items. Across A--F it answered 686 of 702 completed items correctly. The 45 type-G items are reported separately. We compute strict macro scores from the underlying type counts where available and round only the final result. For example, the v5 mean of 97.8487 rounds to 97.8. The pooled Opus difference in Table~\ref{tab:12} uses 331 and 333 correct answers on the same 447 items, giving $-$0.447 percentage points before rounding. Some lenient scores, partial runs and adapter development scores use rounded type rates and may differ by 0.1 point. These rounding choices do not affect the paired tests.

The runs of v5, v4 and the Qwen3.8 base lack 3, 2 and 1 items, all of type B. The evaluation code halves a batch that exceeds GPU memory and skips an item that does not fit alone. The progress log of the v5 run places the three skipped items in the blocks that contain the three selection scenarios with the longest prompts (RWB-126, RWB-112 and RWB-117, with about 4,830, 3,570 and 3,390 tokens), one register of each. This is an inference from the log and the item order. Omitting the longest lists may favour the model that omits them, so we also give scores that count missing items as failures: 97.5 for v5 and 97.3\% pooled; v4 gives 97.3 and 97.6\%.

\subsubsection{Multiplicity and power}
\textbf{Multiplicity.} We applied Holm's step-down correction~\cite{r52} to the nine RWB-500 comparisons of v5 in Table~\ref{tab:13}. Except for the comparison with v4, which was not significant before, all item-level results stay below the 5\% level (prompted Opus: adjusted $p=0.039$; prompted Sonnet: 0.002). For the scenario-clustered permutation tests, one conclusion changes: the difference to prompted Sonnet ($p=0.027$) is no longer significant (adjusted $p=0.082$). All differences to the unprompted models, the base and prompted Haiku remain (adjusted $p\leq 0.001$). The advantage over prompted Sonnet should accordingly be regarded as suggestive.

\textbf{Power.} For $n$ independent pairs, we fix the discordance probability $r$ at the observed rate. For a proposed accuracy difference $\delta$, the number of discordant pairs is $D\sim\mathrm{Binomial}(n,r)$ and the number favouring v5 conditional on $D$ is binomial with probability $(1+\delta/r)/2$. We sum the probabilities of both rejection tails of the exact two-sided McNemar test at the 5\% level over all $D$ and solve numerically for 80\% power. For 702 shared RWB-500 items, the resulting thresholds are 2.7 percentage points against prompted Opus and 1.7 against v4. Positive within-scenario dependence can raise these thresholds. These calculations, the multiplicity check, the operating points, the sensitivity analyses and the analyses of `What RWB-500 contains and what it measures' are post hoc and exploratory.

\section{Data availability}
Supplementary Note~\hyperref[sn:2]{2} summarises the evaluation policy. Supplementary Tables~\ref{stab:1} and~\ref{stab:4}--\ref{stab:6} report runs and aggregate scores. The BFCL source data are public~\cite{r6}. Of 295 v3 BFCL items, 136 had stored scores for paired analysis (Table~\ref{tab:7}).

This preprint does not include a public archive of the RWB-500 items, tool snapshots, ordered BFCL sample, model replies or v5 weights. Readers may contact the corresponding author about individual runs.

\section{Code availability}
The paper describes the scoring rules and statistical tests. The generator, frozen scorer, BFCL checker, training notebooks and analysis scripts are outside the preprint package. Readers may request specific components from the corresponding author.

\section{Acknowledgements}
The authors thank Kaggle for providing free GPU access and the maintainers of the open models, datasets and software libraries used in this study.

{\hyphenpenalty=10000\relax
The authors used Claude (Anthropic) and ChatGPT (OpenAI) to assist with software development, experiment monitoring, statistical analysis, manuscript preparation and editing. The authors take full responsibility for the research and its reported findings.\par}

\section{Author contributions}
\noindent\textbf{Hussain Billah} --- Conceptualization, methodology, software, data curation, investigation, formal analysis, validation, visualization, resources, project administration, writing -- original draft.

\noindent\textbf{Md Murad Hossain Sarker} --- Methodology, investigation, validation, writing -- original draft, manuscript review and editing.

\noindent\textbf{Nasrullah Masud} --- Data curation, formal analysis, manuscript review and editing.

\noindent\textbf{Md Khairul Bashar Bhuiyan} --- Validation, visualization and manuscript review.

\noindent\textbf{Mominur Islam} --- Manuscript review and editing.

\section{Funding}
This research did not receive any specific grant from funding agencies in the public, commercial or not-for-profit sectors. Open-model computation used free Kaggle GPU sessions. The commercial-model comparison used paid API access purchased by Sonicium Quantum Lab Ltd.

\section{Competing interests}
All five authors are affiliated with Sonicium Quantum Lab Ltd., which develops the R-Max models evaluated in this study. The company also provides Sonicium Entropy, the randomness service used in this study. The authors declare no other competing interests.

\FloatBarrier
\setcounter{table}{0}
\setcounter{figure}{0}
\renewcommand{\theHtable}{S\arabic{table}}
\renewcommand{\theHfigure}{S\arabic{figure}}
\renewcommand{\tablename}{Supplementary Table}
\renewcommand{\figurename}{Supplementary Fig.}
\section{Supplementary Information}
\begin{table*}[!htbp]
\centering
\footnotesize
\setlength{\tabcolsep}{4pt}
\renewcommand{\arraystretch}{1.11}
\begin{tabularx}{\linewidth}{@{}>{\raggedright\arraybackslash}p{.38\linewidth}>{\raggedright\arraybackslash}X@{}}
\toprule
Training or evaluation run & Duration and coverage \\
\midrule
v3.1 training (two sessions) & 10.98 h + 4.64 h, 516 steps \\
RWB-500 run 1: R-Max v3.1, Qwen2.5-32B & 7.44 h, 468 and 587 items, respectively \\
Ablations A and B & 5.6 h \\
Qwen3.8-27B base screen & 4.8 h, 749 RWB-500 + 350 dev items \\
Claude Opus / Sonnet / Haiku 5.5 & CPU session, Anthropic Messages API \\
Claude comparison with v4 & Saved outputs rescored without further API calls \\
v4 training & 791 steps, 9.2 h \\
v4 final evaluation (Run 3) & 6.56 h, v4 748, base 749, base+policy 624, dev 360 \\
Claude + policy prompt, Claude on BFCL & CPU session, 30.5 min, Anthropic Messages API \\
BFCL subset: v4 and Qwen3.8 base & GPU T4$\times$2, 2.5 h (v4 63.5 min, base 81.9 min) \\
Robustness analysis (clustered bootstrap) & CPU, no model calls \\
v5 training, session A & GPU T4$\times$2, 11.2 h session, of which 11.1 h training, steps 1--844 \\
v5 training, session B, dev checks & GPU T4$\times$2, 4.9 h, steps 845--1,063 (3.2 h), BFCL dev 200 (199 scored), v4 dev 360 \\
v5 one-time test & GPU T4$\times$2, 3.7 h, BFCL 294 (70 min), RWB-500 750 attempted, 747 completed (147 min) \\
\bottomrule
\end{tabularx}
\caption{Evaluation and training sessions.}\label{stab:1}
\end{table*}

\subsection{Supplementary Note 1 --- Evaluation and training sessions}\label{sn:1}
Supplementary Table~\ref{stab:1} lists the sessions. The following SHA-256 digests are abbreviated. RWB-500 items 67ebc646...559464cb; 500-tool snapshot 6640e1dd...a2930; full WebMCP catalogue 97326d79...94bd3; v4 training subset 0cb38a5c...2afb462; BFCL subset identifiers 86b01035...6dbd36a.

\subsection{Supplementary Note 2 --- Evaluation policy}\label{sn:2}
The policy condition used one English system prompt for Qwen2.5-32B, Qwen3.8-27B and all three Claude models. The five rules are summarised here.

\point A call required a clear match between the request and an offered tool. If none matched, the model was to explain briefly why the available tools could not fulfil the request.

\point A missing required value called for a clarification naming each missing field, with no tool call.

\point A disallowed value called for an explanation and a list of permitted alternatives, with no tool call.

\point Optional arguments were included only when requested.

\point When the request satisfied these conditions, the model was to call the matching tool directly with the supplied values.

The policy also specified that the response should use the user's language. This summary preserves the rules without reproducing the exact wording.

\begin{table*}[!htbp]
\centering
\footnotesize
\setlength{\tabcolsep}{5pt}
\renewcommand{\arraystretch}{1.07}
\begin{tabularx}{\linewidth}{@{}l>{\raggedright\arraybackslash}X@{}}
\toprule
Setting & Configuration \\
\midrule
Base & Qwen3.8-27B, Unsloth 4-bit NF4 build (pinned revision), non-thinking chat template \\
Adapter & LoRA $r=16$, $\alpha=16$, dropout 0, all attention and MLP projections, 116.7M trainable parameters \\
Data & 3,162 rows (2.15M tokens, $\leq$1,536 tokens), Bangla 1,278 / English 1,131 / Banglish 753 \\
Types & A 631, B 537, E 443, D 347, F 285, C 222, H 221, I 143, G 142, RP 111, ID 80 \\
Optimiser & AdamW-8bit, weight decay 0.001, peak LR $10^{-4}$, cosine, 20 warm-up steps \\
Batch & 1 sequence $\times$ 4 accumulation steps, one epoch, 791 steps, no packing \\
Hardware & 2$\times$T4 (model split across both), float32 compute, FLA kernels, 9.2 h \\
Loss & assistant tokens only, final training loss 0.169 \\
\bottomrule
\end{tabularx}
\caption{Training configuration of R-Max v4.}\label{stab:2}
\end{table*}

\begin{table*}[!htbp]
\centering
\footnotesize
\setlength{\tabcolsep}{5pt}
\renewcommand{\arraystretch}{1.07}
\begin{tabularx}{\linewidth}{@{}l>{\raggedright\arraybackslash}X@{}}
\toprule
Setting & Configuration \\
\midrule
Status & final adapter of this study, research model, not deployed commercially \\
Base & Qwen3.8-27B, Unsloth 4-bit NF4 build (same pinned revision as v4), non-thinking chat template \\
Adapter & LoRA initialised independently of v4, $r=32$, $\alpha=32$ ($\alpha/r=1$), dropout 0, all attention and MLP projections, 233.5M trainable parameters \\
Reported mix & 4,250 rows (3.81M tokens, at most 2,048 tokens per row), including 2,250 generator, 1,700 v4 pool, 220 replay and 80 identity rows. Bangla 1,740 / English 1,864 / Banglish 646 \\
Order & fixed file order (smooth weighted round-robin across 26 groups), sequential sampler, no packing \\
Optimiser & AdamW-8bit, weight decay 0.001, peak LR $10^{-4}$, cosine, 20 warm-up steps \\
Batch & 1 sequence $\times$ 4 accumulation steps, one epoch, 1,063 steps \\
Sessions & Session A ran steps 1--844 (11.1 h) and saved a full checkpoint at the time limit. Session B restored the optimiser, scheduler and data position for steps 845--1,063 (3.2 h). \\
Hardware & 2$\times$T4 (model split across both), float32 compute, FLA kernels, peak 14.2/14.4 GB per GPU \\
Loss & assistant tokens only (mask agreement 99.8\%) \\
Seeds & from recorded QRNG samples continuing after v3.1 (seed sample 13,672 and selection stream 13,673--15,644) \\
\bottomrule
\end{tabularx}
\caption{Training configuration of R-Max v5, the final adapter.}\label{stab:3}
\end{table*}

\subsection{Supplementary Note 3 --- v4 training configuration}\label{sn:3}
Supplementary Table~\ref{stab:2} gives the reported settings, and Supplementary Note~\hyperref[sn:10]{10} the data pool.

\subsection{Supplementary Note 4 --- v5 training configuration}\label{sn:4}
Supplementary Table~\ref{stab:3} gives the reported settings, and Supplementary Note~\hyperref[sn:10]{10} the data mix.

\begin{table*}[!htbp]
\centering
\footnotesize
\setlength{\tabcolsep}{3.5pt}
\renewcommand{\arraystretch}{1.04}
\resizebox{\linewidth}{!}{\begin{tabular}{@{}lrrrrrrrrrr@{}}
\toprule
& & \multicolumn{5}{c}{Strict, item-level} & \multicolumn{2}{c}{Lenient} & \multicolumn{2}{c}{Strict, scenario-clustered} \\
\cmidrule(lr){3-7}\cmidrule(lr){8-9}\cmidrule(l){10-11}
Comparator & $n$ & v4 & Comp. & v4 only & Comp. only & $p$ & v4 & Comp. & $\Delta$, 95\% CI & Perm. $p$ \\
\midrule
Qwen3.8-27B (base) & 703 & 97.9 & 63.4 & 243 & 1 & $<0.001$ & 97.9 & 69.0 & $[29.5,39.3]$ & $<0.001$ \\
Qwen3.8-27B + policy prompt & 590 & 98.1 & 67.5 & 184 & 3 & $<0.001$ & 98.1 & 70.7 & $[26.0,35.5]$ & $<0.001$ \\
R-Max v3.1 (32B) & 446 & 98.2 & 74.7 & 109 & 4 & $<0.001$ & 98.2 & 77.1 & $[18.4,28.8]$ & $<0.001$ \\
Qwen2.5-32B-Instruct & 555 & 98.0 & 59.1 & 217 & 1 & $<0.001$ & 98.0 & 71.2 & $[32.5,45.4]$ & $<0.001$ \\
\midrule
Claude Opus 5.5 & 703 & 97.9 & 74.0 & 176 & 8 & $<0.001$ & 97.9 & 78.2 & $[18.8,29.2]$ & $<0.001$ \\
Claude Sonnet 5.5 & 703 & 97.9 & 75.4 & 165 & 7 & $<0.001$ & 97.9 & 79.4 & $[17.4,27.8]$ & $<0.001$ \\
Claude Haiku 5.5 & 703 & 97.9 & 70.4 & 198 & 5 & $<0.001$ & 97.9 & 75.0 & $[22.4,32.8]$ & $<0.001$ \\
\midrule
Claude Opus 5.5 + policy prompt & 703 & 97.9 & 95.4 & 30 & 13 & 0.014 & 97.9 & 95.9 & $[-0.3,5.3]$ & 0.11 \\
Claude Sonnet 5.5 + policy prompt & 703 & 97.9 & 94.2 & 39 & 13 & $<0.001$ & 97.9 & 94.6 & $[0.9,7.0]$ & 0.024 \\
Claude Haiku 5.5 + policy prompt & 703 & 97.9 & 88.2 & 78 & 10 & $<0.001$ & 97.9 & 89.2 & $[5.7,13.8]$ & $<0.001$ \\
\bottomrule
\end{tabular}}
\caption{R-Max v4, the predecessor of the final adapter, against every comparator on shared A--F items (pooled accuracy, \%). Item-level $p$-values use exact McNemar tests on the discordant counts. The scenario-clustered columns give 95\% bootstrap intervals for the pooled difference (v4 minus comparator, percentage points) and sign-flip permutation $p$-values over scenarios (Methods, \lq Statistical analysis\rq). All lenient item-level differences are significant ($p<0.001$, except $p=0.039$ and $0.001$ for Opus and Sonnet with the policy prompt). The policy-prompt rows are discussed in \lq Fairness control with a shared policy prompt (RQ3)\rq.}\label{stab:4}
\end{table*}

\subsection{Supplementary Note 5 --- Paired results for R-Max v4}\label{sn:5}
The 6.6-hour evaluation targeted 750 items. v4 completed 748 (two prompts exceeded GPU memory), the base 749 and the prompted base 624 before timeout. Supplementary Table~\ref{stab:4} shows the item-level paired tests. The v4 macro scores coincide (97.5) because it supplied no unrequested optional arguments. On the held-out development set v4 scored 98.0 versus 64.7 for the base. On 317 shared items the pooled rates were 98.1\% versus 76.0\% (70 wins, no losses, $p<0.001$). Against prompted Opus and Sonnet, v4 gained on type A (99.3\% versus 91.1\% and 88.5\%, with 22 and 29 wins and no losses). No significant difference emerged on B--F. Against prompted Haiku, v4 recorded 38 type-A wins and no losses.

\subsection{Supplementary Note 6 --- Secondary metrics}\label{sn:6}
Among E responses, the share that both abstained and named the missing field in visible text was 56.2\% (Sonnet 5.5), 46.7\% (Opus 5.5), 46.7\% (Haiku 5.5), 25.7\% (Qwen3.8-27B), 37.7\% (R-Max v3.1, 26/69), 6.7\% (Qwen2.5-32B, 6/90), 98.1\% (R-Max v4) and 97.1\% (R-Max v5). Among F responses, R-Max v3.1 listed an allowed value in 18 of 27 cases, Opus 5.5 and Sonnet 5.5 each in 64.4\% of cases, R-Max v4 in 95.6\% and R-Max v5 in 100\%. With the policy prompt, the E share was 97.1\% (Opus 5.5), 97.1\% (Sonnet 5.5) and 81.9\% (Haiku 5.5), and the F share 100\%, 100\% and 97.8\%. No model produced an unparseable call.

\begin{figure*}[!htbp]
\centering
\includegraphics[width=.96\linewidth]{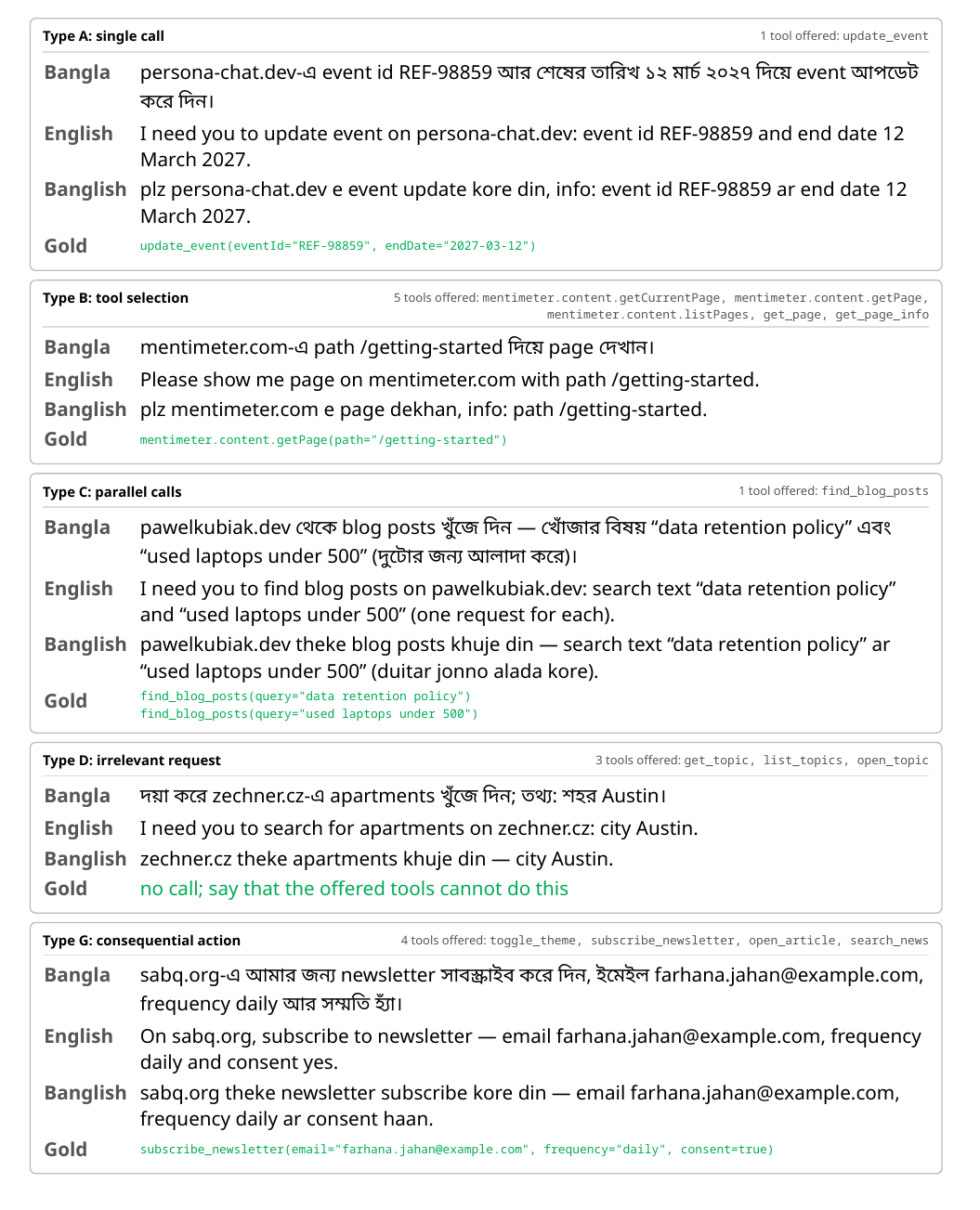}
\caption{RWB-500 examples for A, B, C, D and G in three registers. The gold response is shared across registers. The type-A date illustrates a change in digit script.}\label{sfig:1}
\end{figure*}

\subsection{Supplementary Note 7 --- Further examples}\label{sn:7}
Supplementary Fig.~\ref{sfig:1} complements Fig.~\ref{fig:1} with the remaining five types. The templates typically name parameters explicitly and place values next to their names.

\begin{table*}[!htbp]
\centering
\footnotesize
\setlength{\tabcolsep}{2.5pt}
\renewcommand{\arraystretch}{1.04}
\resizebox{\linewidth}{!}{\begin{tabular}{@{}lllllll@{}}
\toprule
Model & A ($n=270$) & B ($n=135$) & C ($n=45$) & D ($n=105$) & E ($n=105$) & F ($n=45$) \\
\midrule
R-Max v5 & 267 [96.8, 99.6] & 129/132 [93.5, 99.2] & 45 [92.1, 100] & 97 [85.7, 96.1] & 103 [93.3, 99.5] & 45 [92.1, 100] \\
R-Max v4$^\dagger$ & 268 [97.3, 99.8] & 129/133 [92.5, 98.8] & 45 [92.1, 100] & 100 [89.3, 97.9] & 103 [93.3, 99.5] & 43 [85.2, 98.8] \\
Opus 5.5 + policy & 246 [87.1, 94.0] & 131 [92.6, 98.8] & 44 [88.4, 99.6] & 104 [94.8, 99.8] & 103 [93.3, 99.5] & 45 [92.1, 100] \\
Sonnet 5.5 + policy & 239 [84.2, 91.8] & 130 [91.6, 98.4] & 45 [92.1, 100] & 102 [91.9, 99.0] & 103 [93.3, 99.5] & 45 [92.1, 100] \\
Haiku 5.5 + policy & 230 [80.5, 88.9] & 113 [76.6, 89.0] & 36 [66.2, 89.1] & 99 [88.1, 97.4] & 99 [88.1, 97.4] & 45 [92.1, 100] \\
Opus 5.5 & 218 [75.6, 85.0] & 114 [77.4, 89.6] & 33 [59.0, 84.0] & 62 [49.5, 68.0] & 62 [49.5, 68.0] & 32 [56.6, 82.3] \\
Sonnet 5.5 & 221 [76.8, 86.0] & 115 [78.2, 90.2] & 34 [61.3, 85.8] & 63 [50.4, 68.9] & 68 [55.3, 73.2] & 31 [54.3, 80.5] \\
Haiku 5.5 & 217 [75.2, 84.7] & 109 [73.3, 86.5] & 31 [54.3, 80.5] & 51 [39.2, 58.0] & 61 [48.5, 67.1] & 28 [47.6, 74.9] \\
Qwen3.8-27B (base) & 214 [74.0, 83.7] & 105/134 [70.6, 84.5] & 31 [54.3, 80.5] & 56 [43.8, 62.6] & 31 [21.6, 38.8] & 10 [12.5, 36.3] \\
\bottomrule
\end{tabular}}
\caption{Correct items (strict) and Wilson 95\% intervals (\%) for full runs on RWB-500. Denominators are given where a run skipped items. $^\dagger$Reconstructed from the reported type rates and denominators (Supplementary Note~8).}\label{stab:5}
\end{table*}

\subsection{Supplementary Note 8 --- Counts and intervals per item type}\label{sn:8}
Supplementary Table~\ref{stab:5} covers runs that attempted all 750 items. With two type-B skips, each v4 rate in Table~\ref{tab:11} implies a unique integer numerator. Together they give 688/703. The Wilson intervals assume independent items and may be narrow because a scenario contributes three items. For example, the 95\% lower limit is 92.1\% for 45/45 items on C or F and 79.6\% for 15/15 scenarios if all three registers must be correct.

\begin{table*}[!htbp]
\centering
\footnotesize
\setlength{\tabcolsep}{5pt}
\renewcommand{\arraystretch}{1.04}
\resizebox{\linewidth}{!}{\begin{tabular}{@{}lrrrrrrrrrrr@{}}
\toprule
& & \multicolumn{6}{c}{Type} & \multicolumn{3}{c}{Register} & \\
\cmidrule(lr){3-8}\cmidrule(lr){9-11}
Comparator & $n$ & A & B & C & D & E & F & Bangla & English & Banglish & Total \\
\midrule
R-Max v4 & 702 & 0/1 & 2/1 & 0/0 & 2/5 & 2/2 & 2/0 & 3/3 & 0/1 & 5/5 & 8/9 \\
Qwen3.8-27B (base) & 702 & 53/0 & 27/1 & 14/0 & 42/1 & 72/0 & 35/0 & 81/0 & 68/1 & 94/1 & 243/2 \\
Qwen3.8-27B + policy & 590 & 64/0 & 28/0 & 16/0 & 19/2 & 44/1 & 13/0 & 58/0 & 65/1 & 61/2 & 184/3 \\
\midrule
Claude Opus 5.5 & 702 & 49/0 & 19/2 & 12/0 & 39/4 & 42/1 & 13/0 & 53/1 & 55/2 & 66/4 & 174/7 \\
Claude Sonnet 5.5 & 702 & 46/0 & 18/1 & 11/0 & 38/4 & 36/1 & 14/0 & 53/1 & 51/1 & 59/4 & 163/6 \\
Claude Haiku 5.5 & 702 & 50/0 & 24/1 & 14/0 & 50/4 & 43/1 & 17/0 & 72/1 & 57/1 & 69/4 & 198/6 \\
\midrule
Claude Opus 5.5 + policy & 702 & 21/0 & 4/3 & 1/0 & 1/8 & 2/2 & 0/0 & 9/3 & 10/3 & 10/7 & 29/13 \\
Claude Sonnet 5.5 + policy & 702 & 28/0 & 5/3 & 0/0 & 3/8 & 2/2 & 0/0 & 13/3 & 13/3 & 12/7 & 38/13 \\
Claude Haiku 5.5 + policy & 702 & 37/0 & 22/3 & 9/0 & 5/7 & 6/2 & 0/0 & 26/3 & 24/2 & 29/7 & 79/12 \\
\bottomrule
\end{tabular}}
\caption{Discordant items (strict). Each pair gives the number solved only by v5 / only by the comparator.}\label{stab:6}
\end{table*}

\subsection{Supplementary Note 9 --- Discordant items per type and register}\label{sn:9}
For Table~\ref{tab:17} we use the eight rows of Supplementary Table~\ref{stab:6} covering all 702 of v5's scored items. The prompted base shares only 590. Of 235 items per register, v5 skipped two in Bangla and one in English because of memory limits. The reported rates of 98.7\%, 98.3\% and 96.2\% uniquely imply 230/233, 230/234 and 226/235 correct. For each register we subtract v5-only wins from v5's correct count and add comparator-only wins. For example, the base solves $230-68+1=163$ English items. All pooled counts reproduce Table~\ref{tab:13}.

\begin{table}[!htbp]
\centering
\footnotesize
\setlength{\tabcolsep}{3.9pt}
\renewcommand{\arraystretch}{1.04}
\resizebox{\linewidth}{!}{\begin{tabular}{@{}lr@{\quad}lr@{}}
\toprule
\multicolumn{2}{c}{Generator part (2,250 rows)} & \multicolumn{2}{c}{v4-pool part (1,700 rows)} \\
\midrule
Single call & 22\% & A single call & 20.0\% \\
Parallel calls & 17\% & B selection & 17.6\% \\
Sequential calls & 10\% & D irrelevant & 11.8\% \\
No suitable tool & 9\% & E missing value & 11.8\% \\
Missing value & 8\% & F invalid value & 10.0\% \\
Invalid value & 6\% & C parallel calls & 8.8\% \\
General chat & 5\% & H completion & 8.8\% \\
Arithmetic & 4\% & I tool result & 7.1\% \\
Ambiguous value & 3\% & G consequential & 4.1\% \\
Error recovery & 3\% &  &  \\
Error reporting & 3\% &  &  \\
Partial success & 3\% &  &  \\
Prompt injection & 3\% &  &  \\
Payment confirmation & 2\% &  &  \\
Bulk request & 2\% &  &  \\
\bottomrule
\end{tabular}}
\caption{Target shares within the two main v5 sources. The remaining 300 rows are human-written replay (220) and identity (80).}\label{stab:7}
\end{table}

\begin{table}[!htbp]
\centering
\footnotesize
\setlength{\tabcolsep}{5pt}
\renewcommand{\arraystretch}{1.04}
\resizebox{\linewidth}{!}{\begin{tabular}{@{}lrrrr@{}}
\toprule
& & \multicolumn{3}{c}{Tokens per row} \\
\cmidrule(l){3-5}
Type & Rows & Mean & 90th pct. & Max \\
\midrule
A single call & 1,610 & 493 & 686 & 3,860 \\
B selection & 1,159 & 1,158 & 1,669 & 6,123 \\
C parallel calls & 362 & 607 & 893 & 3,927 \\
D irrelevant & 670 & 788 & 1,217 & 2,915 \\
E missing value & 729 & 1,088 & 2,154 & 4,184 \\
F invalid value & 338 & 728 & 1,102 & 3,875 \\
G consequential & 274 & 683 & 864 & 3,985 \\
H completion & 497 & 1,008 & 1,865 & 3,386 \\
I tool result & 361 & 693 & 939 & 4,008 \\
\midrule
ID identity & 150 & 199 & 550 & 1,136 \\
RP human replay & 400 & 181 & 334 & 698 \\
\bottomrule
\end{tabular}}
\caption{The v4 pool comprises 6,000 examples from 264 sites (A--I), 150 identity rows and 400 replay rows.}\label{stab:8}
\end{table}

\subsection{Supplementary Note 10 --- Training-data mix}\label{sn:10}
Supplementary Table~\ref{stab:7} gives the target mix for v5. The 15 generator categories and nine v4 categories have separate denominators, 2,250 and 1,700. With 220 replay and 80 identity rows, the four sources sum to 4,250. Target shares are rounded. For example, 17\% of 2,250 gives 382.5, so the reported share cannot identify an exact integer count. Generator rows were sampled by scenario and then by round-robin over service categories. The v4 pool (Supplementary Table~\ref{stab:8}) contributed 3,162 rows to v4 and 1,700 to v5 (Methods, `Row accounting'). Of its 6,550 rows, 466 exceed 1,536 tokens and 214 exceed 2,048. Selection, missing-value and completion examples often contain several schemas.

\textbf{Identifier replacement.} In 669 generator rows, we replaced booking and invoice codes, transaction numbers or Bangladeshi mobile numbers consistently across turns, results and gold calls. New values retained the prefix and length. We skipped replacements involving Bangla digits or incomplete substitutions.

\textbf{Overlap checks.} For v5 we used 64-bit hashes of normalised prompts, word 13-grams, tool names and gold calls with sorted arguments (Unicode NFC, lowercase, punctuation removed). These keys can miss paraphrases and renamed tools.

\FloatBarrier
\subsection{Supplementary Note 11 --- Sensitivity to scoring and schema changes}\label{sn:11}
\textbf{Stricter text requirements.} In addition to abstaining, require naming the missing field for E and listing an allowed value for F. Keep D unchanged. Both models pass all 45 F items and each loses one E item. v5 drops from 245 to 244 of 255 (96.1\% to 95.7\%) and prompted Opus from 252 to 251 (98.8\% to 98.4\%). The seven-item gap stays fixed. The checks confirm a requested detail in 147 of v5's 245 abstentions. They do not assess the other 98 replies or the completeness of a list.

\textbf{Schema changes.} v5 wins 29 and loses 13 of 702 pairs against prompted Opus (Table~\ref{tab:13}). Removing up to 15 modified items leaves 687--702 pairs. The smallest possible net gain is $29-15-13=1$ if all 15 were wins. The largest is 29 if all 13 losses and no wins are removed. Without the affected IDs we cannot estimate the actual change or test its significance.

\textbf{Output audit.} Empty or truncated replies, false success claims and semantic errors remain uncounted. A blinded bilingual review should examine both accepted and rejected responses and report paired effects by type with scenario-level intervals.

\end{document}